\documentclass[aps,prl,twocolumn,notitlepage,floatfix,10pt,superscriptaddress]{revtex4-2}

\usepackage{amsmath,amssymb}
\usepackage{graphicx}
\usepackage{tikz-cd}
\usepackage[most]{tcolorbox}
\usepackage{enumitem}
\usepackage{booktabs}
\usepackage{placeins}
\usepackage{caption}
\usepackage{ragged2e}
\makeatletter
\long\def\@makecaption#1#2{%
    \par
    \vskip\abovecaptionskip
    \begingroup
      \small\rmfamily
      \justifying\noindent
      \@make@capt@title{#1}{#2}\par
    \endgroup
    \vskip\belowcaptionskip
}
\makeatother

\newtcolorbox{architecturebox}[1][]{
    breakable,
    height fixed for=first and middle,
    fontupper=\small\setlength{\parskip}{2pt},
    colback=gray!5,
    colframe=gray!60,
    colbacktitle=gray!12,
    coltitle=black,
    fonttitle=\bfseries,
    title={#1},
    boxrule=0.6pt,
    arc=2pt,
    left=5pt,
    right=5pt,
    top=6pt,
    bottom=6pt
}
\newtcolorbox{simplebox}{
    colback=white,
    colframe=black!35,
    boxrule=0.6pt,
    arc=2pt,
    left=5pt,
    right=5pt,
    top=4pt,
    bottom=4pt,
    before skip=6pt,
    after skip=6pt
}

\AtBeginDocument{\setlength{\parskip}{0pt plus 1pt}\clubpenalty=300 \widowpenalty=300 \displaywidowpenalty=300 }
\makeatletter
\def\section{\@startsection{section}{1}{\z@}{14pt \@plus 2pt \@minus 2pt}{7pt}{\normalfont\small\bfseries\centering}}
\def\subsection{\@startsection{subsection}{2}{\z@}{11pt \@plus 2pt \@minus 2pt}{5pt}{\normalfont\small\bfseries\centering}}
\def\subsubsection{\@startsection{subsubsection}{3}{\z@}{9pt \@plus 2pt \@minus 1pt}{4pt}{\normalfont\small\itshape\centering}}
\newcommand{\boxtitle}[1]{\par\addvspace{4pt}\noindent\textbf{#1}\par\nobreak\@beginparpenalty\@M}
\makeatother
\newlength{\panellabelwidth}
\newcommand{\panellabel}[1]{{\normalfont\fontsize{10}{12}\selectfont(#1)}}
\newcommand{\panelimage}[1]{\hspace*{\fill}\raisebox{-\height}[0pt][\totalheight]{#1}\hspace*{\fill}}
\newcommand{\panel}[4][]{\begin{minipage}[t]{#3}\vspace{0pt}\raggedright\setlength{\parindent}{0pt}\setlength{\parskip}{0pt}%
  \if\relax\detokenize{#1}\relax
    \rlap{\raisebox{-\height}[0pt][0pt]{\panellabel{#2}}}\panelimage{#4}%
  \else
    \settowidth{\panellabelwidth}{\panellabel{#2}\hspace{4pt}}%
    \raisebox{-\height}[0pt][\totalheight]{\panellabel{#2}\hspace{4pt}\parbox[t]{\dimexpr\linewidth-\panellabelwidth\relax}{\raggedright\normalfont\fontsize{10}{12}\selectfont\itshape #1}}\par
    \nointerlineskip\vspace{4pt}\panelimage{#4}%
  \fi\end{minipage}}

\usepackage{xcolor}
\usepackage{soul}
\usepackage{todonotes}

\newif\ifreview
\reviewfalse %

\begin{document}

\title{Architectures for Fault-Tolerant Photonic Quantum Computing}
\author{Prabha Prasad Nair}
\affiliation{University at Albany, Albany, New York 12222, USA}
\author{Mathew McClure}
\affiliation{University of Rochester, Rochester, New York 14627, USA}
\author{Walid Redjem}
\affiliation{University at Albany, Albany, New York 12222, USA}
\begin{abstract}

Photons carry quantum information over long distances with low decoherence and support high-bandwidth, non-local connections. Weak photon--photon interactions and optical loss, however, make fault-tolerant photonic quantum computing difficult. Several architectures have been proposed in response, differing in how quantum information is encoded, entangled, processed, and protected from errors. In this review, we organize these architectures by information carrier, encoding, entanglement primitive, computational model, and quantum-error-correction strategy. We consider three main families. All-photonic discrete-variable architectures use photonic resource states and fusion measurements. Matter--photon architectures introduce stationary quantum systems to generate photons, mediate interactions, participate in the computational resource, or store quantum information. Continuous-variable architectures use Gaussian optical states together with bosonic encodings such as the Gottesman--Kitaev--Preskill (GKP) code and non-Gaussian resource states. We compare how these architectures address photon loss, probabilistic operations, resource overhead, matter coherence, squeezing, connectivity, and photonic integration. Rather than removing the physical requirements of fault tolerance, each architecture places them on different components of the quantum computer. Understanding these trade-offs is therefore essential for identifying scalable photonic quantum-computing architectures.

\end{abstract}

\maketitle

\section{Introduction}

\subsection*{From Quantum Advantage to Fault-Tolerant Computation}

Quantum advantage refers to the ability of a quantum processor to perform a task beyond the practical capabilities of the best available classical methods. Experimental demonstrations now span several classes of problems, including random-circuit sampling with superconducting processors, Gaussian boson sampling with photonic systems, quantum learning, and beyond-classical quantum simulation~\cite{arute_quantum_2019,wu_strong_2021,zhong_advantage_2020,zhong_phase-programmable_2021,madsen_quantum_2022,huang_quantum_2022,liu_quantum_learning_2025,king_beyond-classical_2025,liu_gaussian_2026}.

These demonstrations address narrowly defined tasks and are not general-purpose quantum computation, which requires universal, programmable processors that operate fault tolerantly. Fault tolerance is difficult to achieve because quantum information is fragile and, by the no-cloning theorem, cannot be copied~\cite{wootters_single_1982}. Quantum error correction (QEC) protects this information by encoding a logical state nonlocally across multiple physical qubits~\cite{shor_scheme_1995,steane_error_1996,knill_theory_1997}. 

The goal of QEC is to simulate a perfect quantum computer with imperfect hardware. Many physical qubits together encode one \textit{logical qubit}, so that errors on a few of them can be detected and corrected. According to the threshold theorem, if the physical error rate is below a threshold value, the logical error rate can be made arbitrarily low by increasing the size of the code~\cite{aharonov_fault-tolerant_2008,aliferis_quantum_2006,gottesman_introduction_2009}. More physical qubits therefore give more protection, but this protection is expensive. In the surface code, the most mature example, physical qubits are arranged on a two-dimensional grid and errors are detected by repeated parity checks between neighbors~\cite{dennis_topological_2002}. Its level of protection is measured by the \textit{code distance}, the minimum number of physical errors that can cause an undetected logical error. The number of physical qubits per logical qubit grows as the square of this distance.

The first elements of fault-tolerant computation have now been realized experimentally. Fault-tolerant logical operations have been demonstrated in trapped-ion processors~\cite{egan_fault-tolerant_2021,ryan-anderson_realization_2021,postler_demonstration_2024}, while programmable logical processing has been demonstrated with neutral-atom arrays~\cite{bluvstein_logical_2024}. Superconducting surface-code experiments have reached the below-threshold regime~\cite{google_suppressing_2023,google_below_2025}. Substantial engineering challenges remain, but no fundamental obstacle to building a large-scale fault-tolerant quantum computer is known~\cite{aharonov_fault-tolerant_2008,babbush_grand_2026}.

\subsection*{Photons as Computational Qubits}

Photons are attractive carriers of quantum information because they can be routed and manipulated at room temperature, and can propagate through free space, optical fibers, and integrated waveguides with little decoherence~\cite{kok_linear_2007,wang_integrated_2020}. They also provide large temporal and frequency bandwidth for rapid processing and multiplexing, and several degrees of freedom for encoding quantum information~\cite{erhard_advances_2020}. Light is a natural choice for transmitting quantum states and connecting spatially separated systems~\cite{kimble_quantum_2008,northup_quantum_2014}.

Single-qubit transformations can be implemented efficiently using linear-optical elements such as beam splitters and phase shifters~\cite{reck_experimental_1994,carolan_universal_2015}. The drawback is that photons barely interact with one another, so deterministic two-qubit gates require an effective interaction between optical states~\cite{kok_linear_2007}. How this interaction is provided is the main difference between photonic architectures.

One option is to use optical nonlinearities. Conventional material nonlinearities, however, are extremely weak at the single-photon level, and deterministic gates are difficult to realize~\cite{shapiro_single-photon_2006}. The interaction can also be induced by measurement. Knill, Laflamme, and Milburn (KLM)~\cite{knill_scheme_2001} showed that linear-optical interference, ancillary photons, photodetection, and feedforward are sufficient for universal quantum computation despite the absence of direct photon--photon interactions. Here, feedforward refers to using the outcome of a measurement to determine a subsequent operation in the optical circuit.

The KLM result opened the way to architectures in which entangled photonic resource states are prepared probabilistically and computation is driven by measurement~\cite{nielsen_optical_2004,browne_resource-efficient_2005}. Matter qubits offer another solution. Atoms, quantum emitters, and other stationary quantum systems can generate photonic entanglement, mediate interactions between photons, or retain quantum information while photons provide communication between distant qubits~\cite{obrien_photonic_2009,slussarenko_photonic_2019,reiserer_cavity-based_2015,lodahl_interfacing_2015,northup_quantum_2014}.

\begin{figure}[!t]
\centering
\includegraphics[width=\columnwidth]{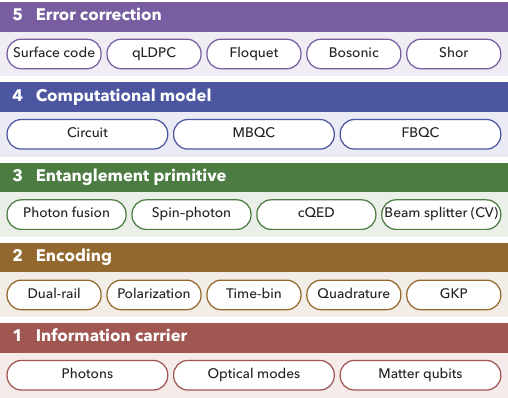}
\caption{\textbf{Architectural stack for photonic quantum computing.} The functional layers run from the physical carrier of quantum information (1) to quantum error correction (5). The entries in each layer are representative examples, and choices in different layers can be combined in several ways. GKP, Gottesman--Kitaev--Preskill; cQED, cavity quantum electrodynamics; CV, continuous variable; MBQC, measurement-based quantum computation; FBQC, fusion-based quantum computation; qLDPC, quantum low-density parity-check.}
\label{fig:photonic-overview}
\end{figure}

Photonic processors can follow either of two computational models, compared in Box~1. In circuit-based quantum computation (CBQC), quantum information evolves through a sequence of gates. In measurement-based quantum computation (MBQC) and the related fusion-based quantum computation (FBQC), entanglement is prepared first and the computation is then performed through measurements~\cite{briegel_persistent_2001,raussendorf_oneway_2001,raussendorf_measurement-based_2003,nielsen_optical_2004,bartolucci_fusion-based_2023}. The two models are computationally equivalent.

Measurement-based approaches suit photons, which are always in motion and are usually destroyed when detected. A two-dimensional cluster state is sufficient for universal quantum computation, but fault tolerance requires a three-dimensional structure, as explained in Box~1.

\begin{architecturebox}[BOX 1 | From quantum circuits to fault-tolerant cluster states]
\boxtitle{Computation by measurement.}
In circuit-based quantum computation (CBQC), quantum information evolves through a sequence of one- and two-qubit gates [panel (a)]. In measurement-based quantum computation (MBQC), the entanglement is prepared first, in the form of a \textit{cluster state}, a grid of qubits linked by $CZ$ gates [panel (b)]. The computation is then performed by measuring the qubits one at a time. Each measurement teleports the logical state to the next qubit, and the choice of measurement basis determines the gate that is applied~\cite{gottesman_demonstrating_1999,raussendorf_measurement-based_2003}. Because measurement outcomes are random, later measurements must be adapted to earlier outcomes. This is why photonic hardware requires feedforward.

\begin{center}
\includegraphics[width=0.98\linewidth]{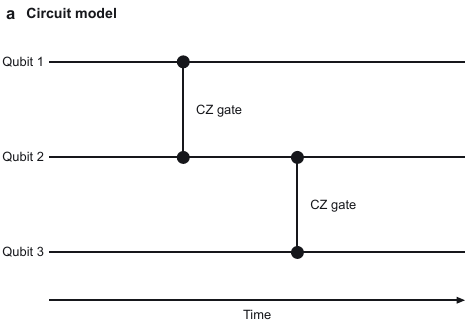}\\[4pt]
\includegraphics[width=0.98\linewidth]{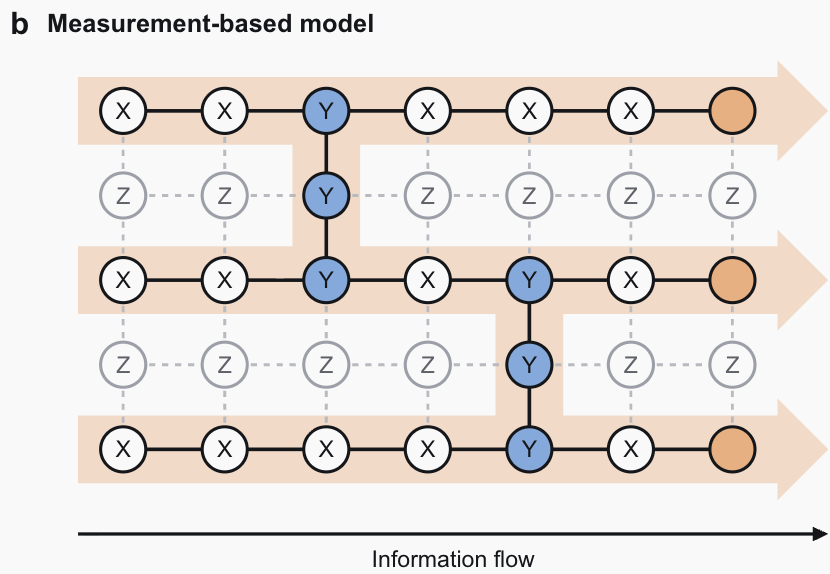}
\end{center}

(a) Circuit with two $CZ$ gates. (b) The same computation on a two-dimensional cluster state. Each shaded row carries one logical qubit. Measurements in $X$ transfer the logical state along a row, measurements in $Y$ (blue) implement the $CZ$ gates, and measurements in $Z$ remove qubits (gray). Orange circles hold the output, up to known Pauli corrections.

\boxtitle{Fault tolerance adds a third axis.}
In panel (b), the time axis of the circuit has become an axis of the lattice. The same correspondence applies to error correction. The surface code encodes a logical qubit in a two-dimensional array and repeats its parity checks in time. Its measurement-based form is therefore a three-dimensional cluster state~\cite{raussendorf_topological_2007}, as summarized in the table below. Most measurement-based architectures in this review aim to generate such a three-dimensional structure, either as a cluster state or as a fusion network.

\begin{center}
\setlength{\tabcolsep}{4pt}\renewcommand{\arraystretch}{1.3}%
\newcommand{\cell}[1]{{\raggedright #1\strut\par}}%
\begin{tabular}{|p{0.31\linewidth}|p{0.27\linewidth}|p{0.30\linewidth}|}
\hline
 & \cell{\textbf{Without error correction}} & \cell{\textbf{With error correction}} \\
\hline
\cell{\textbf{Circuit-based}} & \cell{Line of qubits, gates in time} & \cell{2D surface code, checks repeated in time} \\
\hline
\cell{\textbf{Measurement-based}} & \cell{2D cluster state} & \cell{3D cluster state} \\
\hline
\end{tabular}
\end{center}

\end{architecturebox}

A photonic quantum computer is a quantum information processor in which quantum states of light perform an essential computational function. This definition includes architectures in which photons or optical modes directly carry quantum information, architectures in which entangled photonic states form the computational resource, and hybrid systems in which photons mediate interactions between stationary matter qubits. Conventional trapped-ion and neutral-atom quantum processors, in which light is used primarily for trapping, control, initialization, or readout of matter qubits, fall outside this definition.

We describe each architecture using the functional layers summarized in Fig.~\ref{fig:photonic-overview}: the physical carrier of quantum information, its encoding and entanglement, the computational model, and the implementation of quantum error correction. A choice in one layer does not fix the others. The same computational model can use different entanglement mechanisms, and the same platform can support several encodings and error-correcting codes, as we will see throughout this review.

This review focuses on the hardware and on how quantum states are generated, entangled, interconnected, and measured to meet the requirements of fault tolerance. The central question is how a physical architecture produces the entangled substrate on which a fault-tolerant computation runs, whether this substrate is a three-dimensional cluster state, a fusion network, or an array of interconnected matter qubits. We do not discuss how logical operations are performed on this substrate. We also do not cover the detailed theory of quantum error-correcting codes. Topics such as lattice surgery, twist defects, and magic-state preparation are therefore outside the scope of this review, and we refer the reader to Refs.~\cite{bravyi_universal_2005,horsman_surface_2012,brown_poking_2017,litinski_game_2019,bombin_logical_2023} for these aspects.

Section~II considers all-photonic architectures based on linear-optical fusion and resource-state generation, Section~III examines matter-assisted and spin-photonic approaches, and Section~IV turns to continuous-variable architectures, including Gaussian cluster states, Gottesman--Kitaev--Preskill (GKP) encoding, non-Gaussian resource generation, and hybrid Gaussian--GKP schemes. Section~V compares these approaches and discusses what limits their scalability.

\section{All-Photonic Discrete-Variable Architectures}

All-photonic discrete-variable (DV) architectures encode quantum information in photonic qubits, using degrees of freedom such as optical path, polarization, or time bin~\cite{kok_linear_2007,obrien_photonic_2009,slussarenko_photonic_2019}. State preparation, entanglement generation, computation, and readout rely on single-photon sources, photonic circuits, and photodetection~\cite{kok_linear_2007,wang_integrated_2020}. This section describes how these components are combined into a fault-tolerant processor, then turns to loss tolerance, resource-state generation, and hardware overhead.

\subsection{Fusion-Based Quantum Computation}

\subsubsection*{The fusion-based framework}

Fusion-based quantum computation (FBQC) relies on small entangled photonic states, called \textit{resource states}, which are connected through joint measurements known as \textit{fusion operations}~\cite{browne_resource-efficient_2005,bartolucci_fusion-based_2023}. These operations are typically implemented using linear-optical circuits and photodetection and are generally probabilistic. However, their outcomes are heralded, allowing successful and failed fusion attempts to be distinguished. The arrangement of resource states and the pattern of fusion measurements define the \textit{fusion network}. The fusion outcomes also provide information that can be used for quantum error correction. The same measurements thus drive the computation and extract the error syndrome, as summarized in Box~2~\cite{bartolucci_fusion-based_2023}.

In gate-based linear-optical quantum computing, probabilistic entangling gates must be promoted toward near-deterministic operation using ancillary photons, teleportation, and active feedforward, as in the KLM scheme~\cite{knill_scheme_2001}. The photons carrying the computational state may then need to survive several optical stages. Conventional photonic MBQC avoids this sequential gate structure but shifts the difficulty to constructing large entangled cluster states from probabilistic optical operations~\cite{raussendorf_measurement-based_2003,nielsen_optical_2004,browne_resource-efficient_2005,kieling_percolation_2007,zaidi_near-deterministic_2015}.

FBQC relaxes both requirements. Small resource states are continuously generated, connected through fusion measurements, and consumed as the computation proceeds. Individual photons need only survive resource-state preparation, routing, fusion, and detection rather than the full duration of the logical computation. Fusion failures are heralded, so the error-correction protocol can account for the missing parity information~\cite{bartolucci_fusion-based_2023,bartolucci_comparison_2025}. What remains difficult is generating the resource states efficiently, routing them into the fusion network, and keeping optical loss low enough throughout.

\begin{architecturebox}[BOX 2 | Fusion-based quantum computation]
\boxtitle{Resource states.}
FBQC is built from small entangled states that are repeatedly generated and subsequently connected by fusion measurements~\cite{browne_resource-efficient_2005,bartolucci_fusion-based_2023}. These resource states can be represented as graph states, in which each vertex represents a physical or encoded qubit and each edge represents an entangling connection between two qubits. Representative four- and six-qubit ring resource states are illustrated below.

\begin{center}
\includegraphics[width=0.8\linewidth]{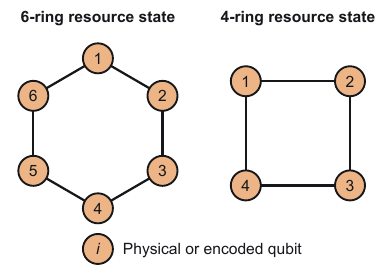}
\end{center}

A graph state can be prepared by initializing each qubit in the state $|+\rangle=(|0\rangle+|1\rangle)/\sqrt{2}$ and applying a controlled-$Z$ operation between qubits connected by an edge~\cite{hein_multiparty_2004,schlingemann_quantum_2001}.

The resource state can also be characterized by \textit{stabilizers}, products of Pauli operators for which the state is a $+1$ eigenstate. For example, the four-qubit ring shown above has the stabilizers

\[
\begin{aligned}
K_1 &= X_1Z_2Z_4, \qquad K_2 = X_2Z_1Z_3,\\
K_3 &= X_3Z_2Z_4, \qquad K_4 = X_4Z_1Z_3.
\end{aligned}
\]

Each stabilizer relates a qubit to its two neighbors in the graph. These correlations provide the basis for constructing error-detection checks from fusion measurement outcomes, as discussed below.

\boxtitle{Fusion.}
Two photons, $j$ and $k$, belonging to different resource states are jointly measured. The standard fusion measurement used in FBQC is equivalent to a Bell-state measurement and simultaneously measures the two commuting Pauli operators~\cite{browne_resource-efficient_2005,bartolucci_fusion-based_2023}

\[
X_jX_k\qquad\text{and}\qquad Z_jZ_k,
\]

with classical outcomes $m_X,m_Z\in\{+1,-1\}$.

The operation is illustrated below. The two measured qubits are consumed, while the measurement outcomes determine how correlations are established between the surviving parts of the two resource states. The link $i$--$l$ is a graph edge up to a local Hadamard gate.

\begin{center}
\includegraphics[width=0.8\linewidth]{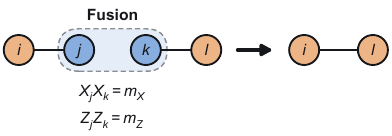}
\end{center}

\boxtitle{Stabilizers and syndrome extraction.}
In FBQC, check operators are constructed by combining the stabilizers of the initial resource states with the operators measured during fusion. Certain products of fusion measurement operators correspond to products of the initial resource-state stabilizers. These check operators have a fixed eigenvalue of $+1$ in the absence of errors in resource-state preparation or fusion measurements. Although individual fusion outcomes are random, their products must satisfy known parity constraints.

The example below illustrates one such check operator, constructed from four fusion measurements:

\[
C=(X_3X_4)(Z_5Z_6)(X_7X_8)(Z_2Z_9).
\]

In the absence of errors, the product of the measured parity outcomes is $C=+1$. Consider an $X$ error on qubit 2 before its fusion measurement. This error reverses the outcome of $Z_2Z_9$, changing the overall parity to $C=-1$. Such a violation of the expected parity is called a \textit{syndrome event}. Similarly, errors during resource-state preparation or fusion measurements can produce syndrome events~\cite{bartolucci_fusion-based_2023}.

A single check generally cannot identify the location of an error. However, an extended fusion network contains many overlapping checks, forming a \textit{syndrome graph}. An error can affect several neighboring checks, producing a characteristic pattern of syndrome events. By analyzing these patterns, a classical decoder can infer the most likely error locations and determine the corresponding correction. The redundancy provided by a sufficiently large fusion network allows logical errors to be suppressed as the code distance increases, provided the physical error rates remain below the fault-tolerance threshold~\cite{raussendorf_topological_2007,bartolucci_fusion-based_2023}.

\begin{center}
\includegraphics[width=0.8\linewidth]{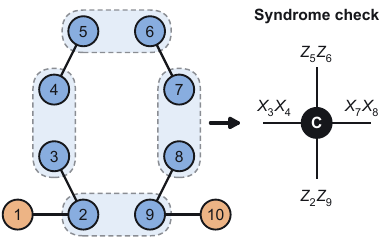}
\end{center}

\boxtitle{Physical implementation of fusions.}
For dual-rail photonic qubits, in which each photon occupies one of two waveguides, fusions require only waveguide crossings, 50:50 couplers, and photodetectors~\cite{browne_resource-efficient_2005}. The two standard circuits are shown below, together with the graph states obtained after success and failure, up to local Hadamard gates.

In \textit{Type-I} fusion, one waveguide from each qubit enters a 50:50 coupler followed by two detectors. Detecting exactly one photon heralds success, and the remaining photon, in the two undetected waveguides, becomes qubit $b$ of the merged state. In \textit{Type-II} fusion, the measurement described above, each qubit first passes through a 50:50 coupler that acts as a Hadamard gate, and all four waveguides are detected. One photon in each detector pair heralds success and yields both parities, whereas two photons in the same pair reveal only $X_jX_k$. Without ancillary photons, both fusions succeed with probability $1/2$.

\begin{center}
\includegraphics[width=0.98\linewidth]{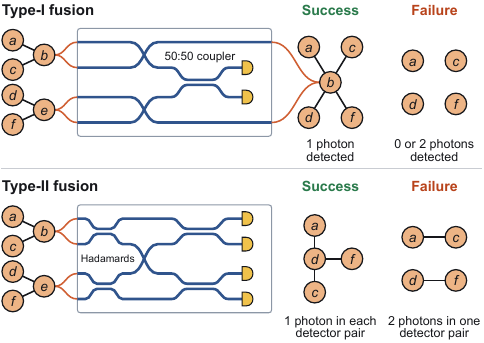}
\end{center}

Fusion failure has different consequences for the two operations. Type-I failure measures the fused qubits $b$ and $e$ in the $Z$ basis, which removes them together with their links and cuts both chains. Type-II failure measures them in the $X$ basis. The two qubits are also lost, but their neighbors remain linked, so neither chain is cut. Type-II failure is therefore less damaging to the cluster state. Type-I fusion is nevertheless very useful for growing a long chain from shorter ones, because a successful fusion consumes one photon instead of two. Joining chains of $n$ and $m$ qubits end to end then gives a chain of $n+m-1$ qubits~\cite{browne_resource-efficient_2005}.

\end{architecturebox}

\subsubsection*{Architecture of an FBQC processor}

Fault-tolerant FBQC requires a fusion network whose spatial and temporal correlations provide the redundancy needed for quantum error correction. The resulting structure is three-dimensional. Two dimensions describe the encoded state, while the third represents its evolution through successive rounds of syndrome extraction~\cite{dennis_topological_2002,herrera-marti_photonic_2010,bartolucci_fusion-based_2023,paesani_high-threshold_2023}.

\begin{figure*}[!t]
\centering
\includegraphics[width=0.85\textwidth]{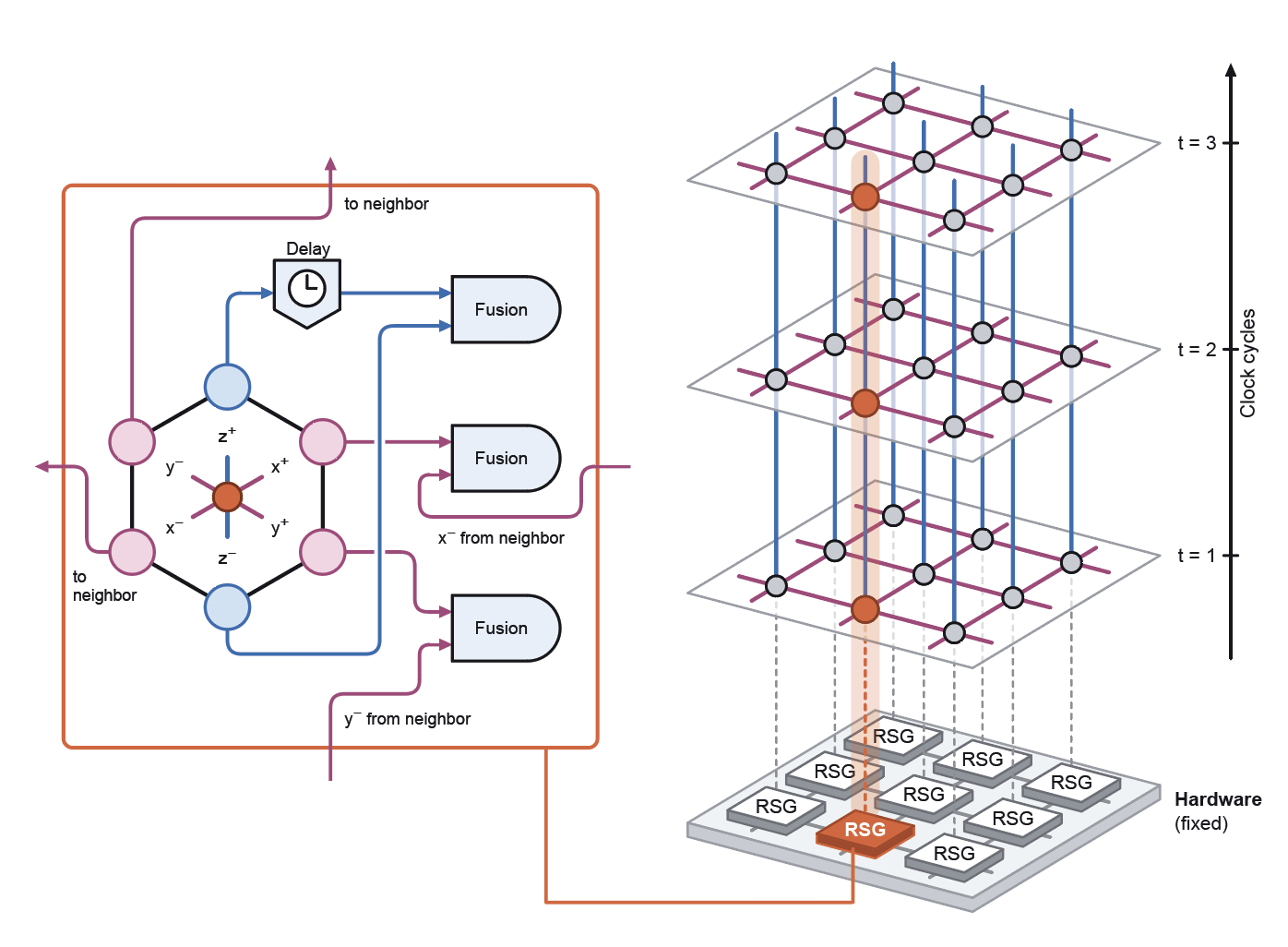}
\caption{\textbf{Architecture and spacetime interpretation of an FBQC
processor.} Pink and blue denote spatial and temporal connections, respectively,
and orange marks the same resource-state generator (RSG) in both panels.
Left, photon routing in one module: In each clock cycle, the RSG
produces a 6-ring resource state. The $x^{+}$ and $y^{+}$ qubits are fused
locally with the $x^{-}$ and $y^{-}$ qubits received from neighboring modules,
while the module's own $x^{-}$ and $y^{-}$ qubits are sent to its other
neighbors. An optical delay stores the $z^{+}$ qubit until it can be fused with
the $z^{-}$ qubit generated in the next clock cycle.
Right, hardware and fusion network: A fixed two-dimensional array of
RSGs adds one layer of resource states (circles) per clock cycle. Fusions within
a layer and between successive layers build a three-dimensional fusion network,
whose measurement outcomes provide the syndrome information required for
fault-tolerant quantum computation. The shaded column follows a single RSG
through successive cycles. Adapted from Ref.~\cite{bombin_interleaving_2021}.}
\label{fig:fbqc-interleaving}
\end{figure*}

At the hardware level, the processor consists of resource-state generators (RSGs), fusion modules, optical routing, delay lines, photodetectors, and classical feedforward. Each RSG repeatedly produces a small entangled state whose photons are routed toward fusion measurements with photons generated by neighboring modules or during different clock cycles. Optical delays and switches synchronize these photons, allowing a two-dimensional hardware layout to generate a three-dimensional spacetime network, as illustrated in Fig.~\ref{fig:fbqc-interleaving}~\cite{bartolucci_fusion-based_2023,bombin_interleaving_2021}. PsiQuantum~\cite{psiquantum_manufacturable_2025} has demonstrated several of these building blocks in a commercial 300-mm silicon photonics process, including heralded single-photon sources, on-chip superconducting detectors, and two-qubit fusion with a Bell-state fidelity of $99.22\%$, not accounting for loss.

The 6-ring construction of Bartolucci \textit{et al.}~\cite{bartolucci_fusion-based_2023} provides a representative example. Here, the fusion network reproduces the spacetime syndrome structure of the surface code~\cite{dennis_topological_2002,herrera-marti_photonic_2010,bartolucci_fusion-based_2023,bombin_interleaving_2021}. A two-dimensional surface-code patch encodes the logical information, while successive fusion layers implement repeated rounds of syndrome extraction and extend the protected logical state through time.

Other choices of resource state and fusion connectivity give different stabilizer checks, and hence different error-correcting codes. Surface-code, Floquet color-code, and quantum low-density
parity-check (qLDPC) constructions have all been explored~\cite{bartolucci_fusion-based_2023,paesani_high-threshold_2023,chan_tailoring_2025,chen_fusion-based_2026}.

\subsubsection*{Scaling the fusion network through interleaving}

A larger fusion network gives stronger error protection, provided the physical error rates remain below the fault-tolerance threshold~\cite{bartolucci_fusion-based_2023,bombin_interleaving_2021}.

To increase the size of the fusion network, one can either use more resource-state generators (RSGs) operating in parallel or reuse the same generators over several clock cycles. The latter approach, known as \textit{interleaving}, uses optical delays to route resource states generated at different times into different spatial positions of the fusion network~\cite{bombin_interleaving_2021}. In principle, a single sufficiently fast RSG could supply the resource states required for a fault-tolerant logical qubit, provided that sufficient temporal multiplexing and low-loss optical routing are available. The price is additional optical storage, routing complexity, and latency. Longer optical paths also add photon loss, which limits how extensively the hardware can be time-multiplexed~\cite{bombin_interleaving_2021}.

\subsection{Fault Tolerance and Resource-State Design}

Fault-tolerant FBQC must address three main sources of imperfections: photon loss, probabilistic fusion failure, and errors in resource-state preparation or fusion measurements. Photon loss removes a physical qubit, while fusion failure results in only partial measurement information being available. Both events can be identified from the detection outcomes and are therefore referred to as \textit{heralded errors}. Other imperfections, such as imperfect photon interference or detection errors, can produce incorrect measurement outcomes without being directly identified. These \textit{unheralded errors} must instead be detected through quantum error correction. Fault-tolerant fusion networks should contain enough redundancy to tolerate both types~\cite{bartolucci_fusion-based_2023,bartolucci_comparison_2025}.

\subsubsection*{Photon loss}

Photon loss is one of the dominant error mechanisms in photonic quantum computing. In dual-rail encoding, a qubit is represented by a single photon shared between two optical modes, typically two waveguides. Photon loss can occur during propagation, coupling, or detection. Since each dual-rail qubit contains exactly one photon, an unexpected absence of photons at the measurement stage can reveal a loss event, although it does not identify where along the optical path the loss occurred. What is known is which fusion measurement is affected. Such events can therefore be treated as \textit{erasures}, errors that are flagged at a known position in the fusion network~\cite{ralph_loss-tolerant_2005,varnava_loss_2007,dawson_noise_2006,stace_thresholds_2009,barrett_fault-tolerant_2010,bartolucci_comparison_2025}. Each loss leaves a hole at that position. Below a certain loss probability, the redundancy of the network allows the decoder to recover the logical information despite these holes.

This tolerance is quantified by the \textit{loss-per-photon threshold} (LPPT), which defines the maximum photon-loss probability below which enlarging the fusion network, and thus increasing the code distance, progressively suppresses logical errors. Above this threshold, a larger network no longer helps~\cite{bartolucci_comparison_2025}.

One way to increase the LPPT is to introduce redundancy directly into the photonic resource state through local encoding. Instead of representing each qubit of the fusion network by a single photon, it is replaced by an encoded photonic block. In a $\{2,2\}$ Shor-encoded 6-ring, for example, each of the six qubits is replaced by four physical qubits, producing a 24-photon resource state~\cite{wein_minimizing_2024,bartolucci_comparison_2025}. The logical information can then survive the loss of some of the photons within the encoded block. Shor or quantum-parity codes, graph codes, and optimized local encodings provide different implementations of this idea~\cite{ralph_loss-tolerant_2005,paesani_high-threshold_2023,bell_optimizing_2023,song_encoded-fusion-based_2024,bartolucci_comparison_2025}.

\subsubsection*{Fusion failure and adaptivity}

Fusion failure provides a second source of missing information. With passive linear optics and standard photodetection, a two-photon Bell-state measurement succeeds with probability $1/2$, because only two of the four Bell states can be unambiguously distinguished~\cite{calsamiglia_maximum_2001}. A successful fusion provides both $XX$ and $ZZ$ parity outcomes. When the fusion fails, the measurement is equivalent to measuring the two photons individually, allowing either the $XX$ or $ZZ$ parity to be recovered, depending on the measurement basis. The detection outcomes reveal whether both parities or only one have been obtained, so the decoder can account for the missing information. Too many failures nevertheless compromise fault tolerance~\cite{bartolucci_fusion-based_2023,bartolucci_comparison_2025}.

\begin{figure}[!t]
\centering
\includegraphics[width=\columnwidth]{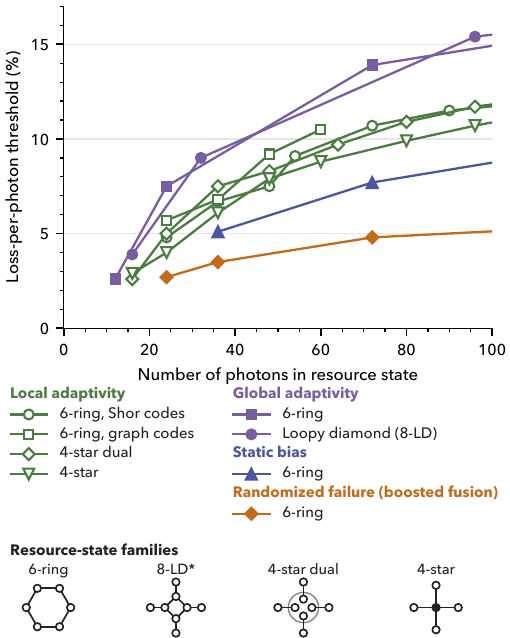}
\caption{\textbf{Loss tolerance of representative FBQC resource states and fusion strategies.}
Loss-per-photon threshold (LPPT) as a function of the number of photons in the resource state for representative 4-star, 4-star-dual, 6-ring, and loopy-diamond fusion networks. The curves compare randomized fusion failure, static biasing, and local or global adaptive measurement strategies. Increasing the local encoding generally improves the loss tolerance, while increasingly powerful adaptive strategies shift the threshold--resource trade-off toward higher LPPT at smaller resource-state sizes. Randomized-failure values assume boosted fusion, as does the 24-photon point of the 6-ring with graph codes; all other values assume unboosted fusion. The schematics at the bottom illustrate representative primitives associated with the corresponding fusion-network families. The 8-LD$^{*}$ icon shows one equivalent graph state of the loopy-diamond resource~\cite{bartolucci_comparison_2025,bombin_fault-tolerant_2023}. Threshold data are taken from Table~2 of Ref.~\cite{bartolucci_comparison_2025}, which compiles results from Refs.~\cite{bartolucci_fusion-based_2023,bombin_increasing_2023,bombin_fault-tolerant_2023,bell_optimizing_2023,pankovich_high-photon-loss_2024,song_encoded-fusion-based_2024}.}
\label{fig:fbqc-loss-tolerance}
\end{figure}

One approach to reducing fusion failures is to increase the success probability of the physical Bell-state measurement using additional ancillary photons~\cite{grice_arbitrarily_2011}. These photons must also be generated, routed, and detected, and each of them can be lost. Unlike local encoding, boosting does not necessarily add redundancy against loss, so the gain in success probability has to be weighed against the additional loss and resource overhead~\cite{bartolucci_comparison_2025}.

A complementary approach is \textit{encoded fusion}, which exploits redundancy by encoding each logical qubit across multiple physical photons. Instead of relying on a single Bell-state measurement, the logical fusion is distributed across several physical fusion measurements between encoded blocks. The logical parity outcomes can then be reconstructed even when some physical measurements fail or photons are lost~\cite{paesani_high-threshold_2023,bell_optimizing_2023,song_encoded-fusion-based_2024}.

Another strategy is to exploit the partial information available after an unsuccessful fusion through biased and adaptive measurements. In a fusion network, the $XX$ and $ZZ$ parity outcomes generally contribute to different parts of the syndrome structure. Since a fusion failure preserves one parity outcome but not the other, the measurement basis can be chosen to preferentially retain the information that is more useful for error correction. For example, in the simplified syndrome check illustrated in Box~2, the $XX$ and $ZZ$ outcomes contribute to different directions of the check. If earlier fusions have already lost outcomes along one direction, the basis of the next fusion can be chosen so that, if it fails, the lost outcome lies along the other direction. The missing outcomes are then less likely to join into a chain that crosses the network and causes a logical error. Static strategies fix the measurement bias in advance, whereas adaptive strategies use previous fusion outcomes to modify subsequent measurement bases through feedforward~\cite{bombin_increasing_2023,bartolucci_comparison_2025}. Exposure-based adaptivity extends this idea across the fusion network by preferentially preserving parity information whose loss would be most likely to extend an existing cluster of erasures~\cite{bartolucci_comparison_2025}.

The fusion primitive can also be generalized beyond two-qubit Bell measurements. Pankovich \textit{et al.}~\cite{pankovich_high-photon-loss_2024} proposed linear-optical architectures in which each fusion is an encoded Greenberger--Horne--Zeilinger (GHZ)-state measurement that acts jointly on four qubits instead of two. This may seem counterintuitive, because a four-qubit measurement is harder to perform than a two-qubit one. The benefit is that the resource states become much simpler, reduced to encoded two-qubit linear chains. Part of the difficulty is thus moved from the preparation of the resource state to the fusion measurement, which provides another way to improve loss tolerance. Section~III.C describes a related architecture in which matter makes these measurements near deterministic.

\subsubsection*{Resource-state design and loss tolerance}

The resulting LPPT depends jointly on the local encoding, the geometry of the fusion network, and the measurement strategy. Fig.~\ref{fig:fbqc-loss-tolerance} summarizes representative results for 6-ring, 4-star, 4-star-dual, and loopy-diamond fusion networks~\cite{bartolucci_comparison_2025,bombin_increasing_2023}. The number of photons in the resource state is used as a simple measure of resource complexity~\cite{bartolucci_comparison_2025}.

The comparison shows a strong trade-off between loss tolerance and resource-state complexity. For the $\{2,2\}$-encoded 6-ring, randomized fusion failure gives an LPPT of approximately $2.7\%$, even with boosted fusion. Exposure-based adaptivity raises the threshold to approximately $7.5\%$ for the same 24-photon resource state, without boosting~\cite{bartolucci_comparison_2025,bombin_increasing_2023}. Larger local encodings can increase the threshold further, while more effective adaptive strategies can achieve a given threshold with fewer photons~\cite{bartolucci_comparison_2025}. However, photon number alone does not determine the physical cost. Different graph structures containing similar numbers of photons can require very different numbers of elementary states and fusion attempts to prepare~\cite{bartolucci_comparison_2025,wein_minimizing_2024}. We now turn to how efficiently these states can be generated.

\subsection{Resource-State Generation}

\begin{figure*}[!t]
\centering
\includegraphics[width=0.9\textwidth]{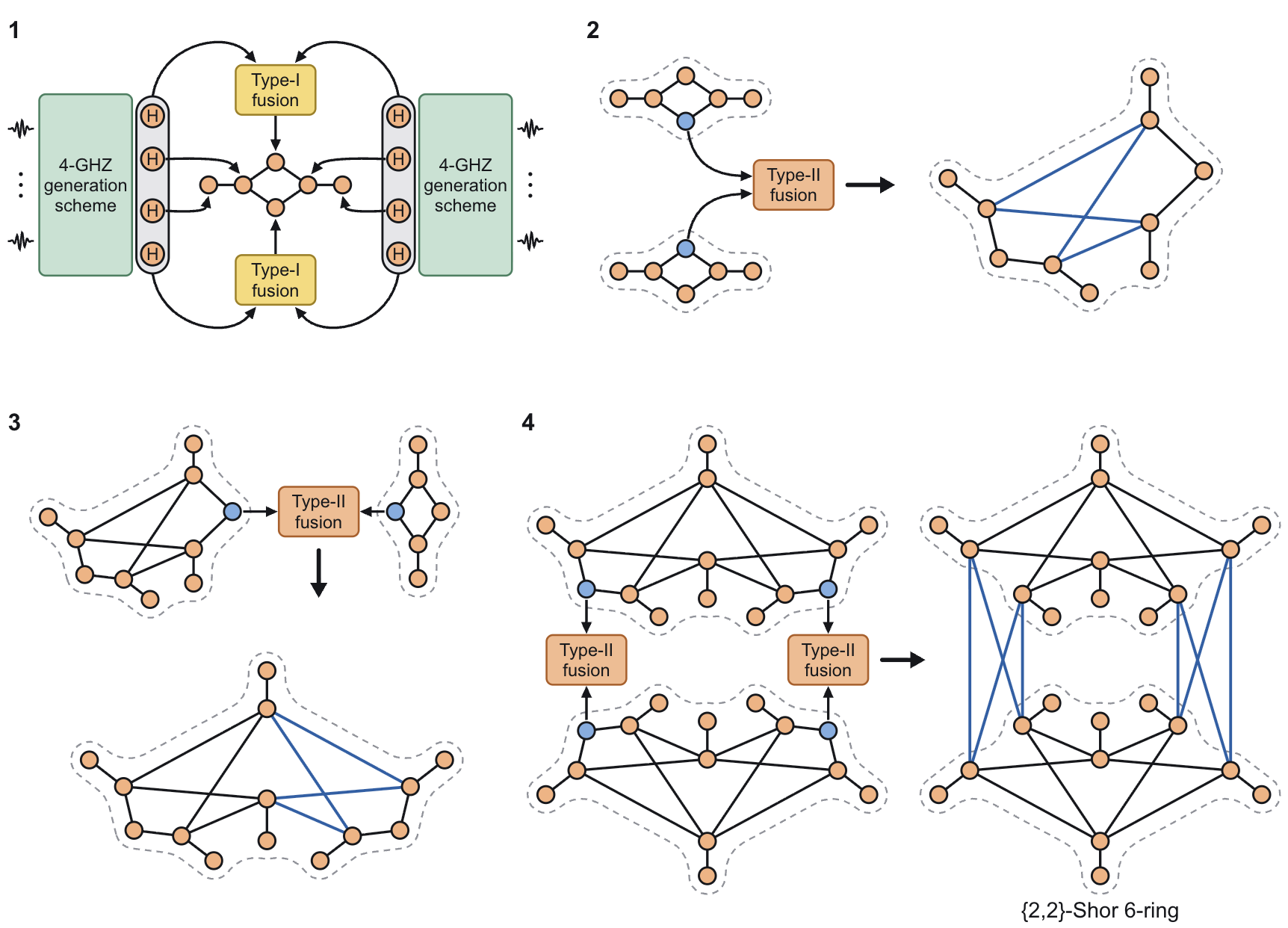}
\caption{\textbf{Assembly of a $\{2,2\}$-Shor-encoded 6-ring resource state
from four-photon GHZ states.} Circles denote photons, and lines denote the
entangling links of the corresponding graph state. Dashed contours group the
photons of each input state and, in the final ring, its two halves. In steps 2
to 4, blue circles mark the photons measured by the Type-II fusions, and blue
lines mark the links created by these fusions. Only successful fusion outcomes
are shown.
(1) Hadamard gates (H) convert two four-photon GHZ states into
star-shaped graph states, up to a local Hadamard gate. Two Type-I fusions, each consuming one photon, join
them into a six-photon state.
(2) A Type-II fusion measures one photon from each of two six-photon
states and links the neighbors of the first photon to those of the second,
which yields a 10-photon state.
(3) A Type-II fusion with a third six-photon state yields a 14-photon
half-ring.
(4) Two Type-II fusions join two half-rings into the final 24-photon
state. Each of the six ring qubits is encoded in four photons, drawn as two
ring nodes with one outer photon each. The complete assembly uses 12 GHZ
states, 12 Type-I fusions, and 6 Type-II fusions, assuming that every fusion
succeeds. Adapted from Ref.~\cite{melkozerov_single-photon-boosted_2026}.}
\label{fig:shor_six_ring}
\end{figure*}

\subsubsection*{Hierarchical resource-state generation}

FBQC resource states are assembled hierarchically from smaller photonic building blocks. The simplest examples are Bell states, maximally entangled two-qubit states such as $|\Phi^+\rangle=(|00\rangle+|11\rangle)/\sqrt{2}$, which are equivalent up to local transformations to a two-qubit graph state. Their multipartite extension is the GHZ state, such as $|\mathrm{GHZ}_3\rangle=(|000\rangle+|111\rangle)/\sqrt{2}$, which is similarly equivalent up to local transformations to a three-qubit linear graph state.

Bell pairs, GHZ states, and other few-photon graph states can serve as \textit{seed states} or \textit{primitive states}, which are progressively combined through heralded linear-optical fusion operations~\cite{browne_resource-efficient_2005,gimeno-segovia_ballistic_2015,lee_graph-theoretical_2023}.

Larger resource states are assembled using the Type-I and Type-II fusions described in Box~2. A successful Type-I fusion consumes one photon instead of two, which makes it more photon-efficient, but its failure can be more destructive to the input graph states~\cite{browne_resource-efficient_2005}.

This hierarchical construction is illustrated in Fig.~\ref{fig:shor_six_ring}. Small graph states are progressively combined through fusion operations until the target resource state is obtained. The construction path is generally not unique. Different seed states, intermediate graph structures, and fusion sequences can produce the same target state with very different resource costs. A failure at a late stage is especially costly because it can discard a large intermediate state that has already required several successful operations. The aim is to find the sequence of fusion operations that minimizes the average resources required to produce the target state~\cite{lee_graph-theoretical_2023,wein_minimizing_2024}.

\subsubsection*{Multiplexing and resource delivery}

\begin{figure*}[!t]
\centering
\includegraphics[width=\textwidth]{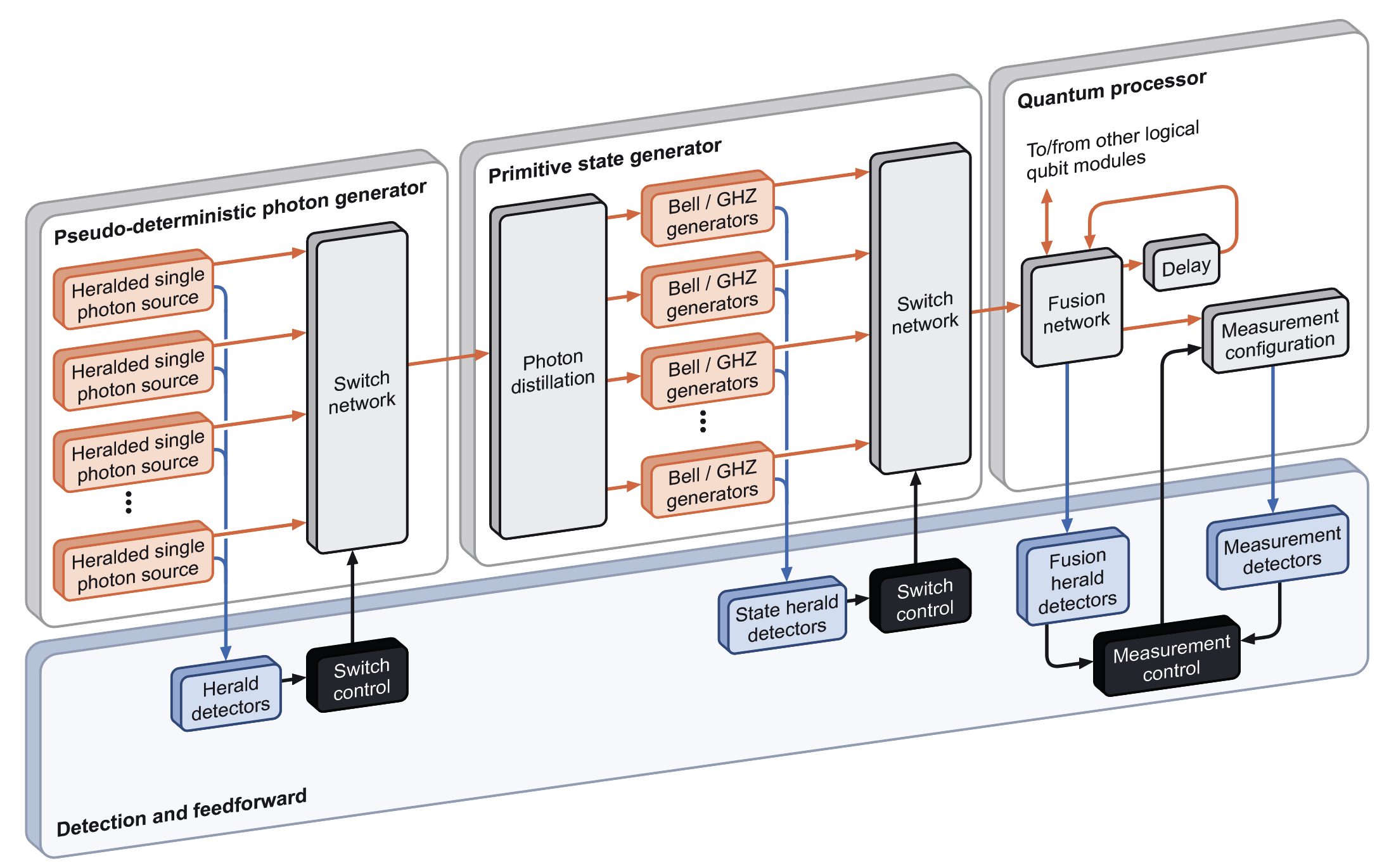}
\caption{\textbf{Modular architecture for fusion-based photonic quantum
computing.} Orange, blue, and black arrows denote propagating photons, photons
sent to detectors, and classical signals, respectively.
Pseudo-deterministic photon generator: Each source, for example a
microring resonator driven by spontaneous four-wave mixing, probabilistically
emits a signal--idler photon pair. Detection of the idler heralds the signal
photon. The herald outcomes set a switch network, which includes the optical
delay needed for this feedforward and delivers synchronized photons to the next
stage. Primitive state generator: Photon distillation converts $n$
input photons into $m<n$ photons of higher indistinguishability. These photons
feed probabilistic Bell and GHZ state generators, and a second switch network
routes only the successfully heralded states onward.
Quantum processor: The fusion network combines the small entangled
states into larger resource states through Type-I or Type-II fusion. A delay
line stores photons between successive fusion steps, and optical links allow
fusion with other logical-qubit modules. The fusion and measurement outcomes set
the bases of subsequent measurements through the measurement control unit. The
heralding of photon distillation is omitted for clarity.
Redrawn and adapted from the Dedalo architecture~\cite{quix_dedalo_2026}.}
\label{fig:modular_architecture}
\end{figure*}

Fig.~\ref{fig:modular_architecture} shows how these steps are organized in a complete processor. Photons from single-photon sources are sent to seed-state generators, which prepare small entangled states such as Bell and GHZ states. These states are then sent to the fusion network, where they are combined into larger resource states. Because each stage is probabilistic, many attempts are made and only the successful ones, identified by heralding, are passed on. This multiplexing relies on active switch networks, delay lines, and feedforward, and it makes each stage pseudo-deterministic~\cite{hamerly_multiplexing_2023,slussarenko_photonic_2019}.

Multiplexing can be implemented spatially, using many sources and preparation circuits in parallel, or temporally, by repeatedly operating a smaller number of modules and storing successful outputs~\cite{hamerly_multiplexing_2023}. Each additional multiplexing stage increases the optical depth and exposes the photons to additional propagation, coupling, switching, and storage losses. 

\subsubsection*{Photonic seed-state generation}

The seed states themselves can be generated in several ways. The first method starts from individual photons and creates entanglement through linear-optical interference and heralded measurement. The photons may originate from probabilistic nonlinear sources based on spontaneous parametric down-conversion or spontaneous four-wave mixing (SFWM), where photon pairs are generated probabilistically and detection of one photon can herald the presence of a single photon~\cite{eisaman_single-photon_2011,wang_integrated_2020}. Alternatively, deterministic and near-deterministic quantum emitters, such as semiconductor quantum dots, can provide photons sequentially on demand~\cite{senellart_high-performance_2017,maring_versatile_2024}. 

\begin{figure*}[!t]
\centering
\panel[GHZ generation: deterministic SPS]{a}{\textwidth}{\includegraphics[width=0.97\linewidth]{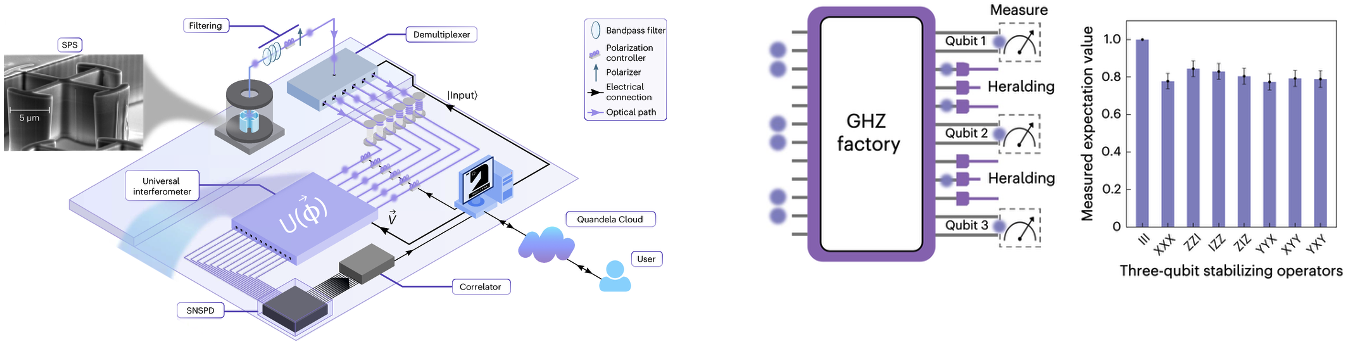}}\\[8pt]
\panel[GHZ generation: heralded SPS]{b}{\textwidth}{\includegraphics[width=0.97\linewidth]{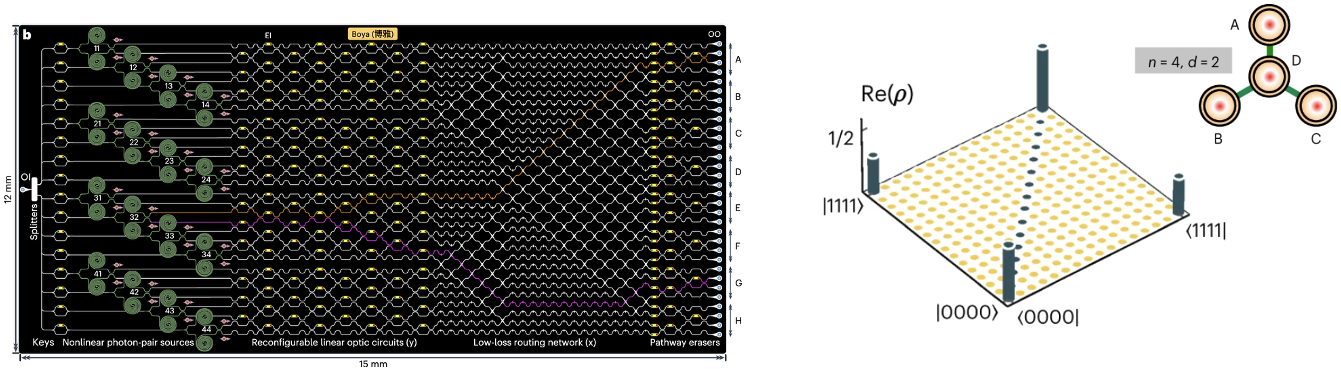}}
\caption{\textbf{Representative experimental approaches to photonic GHZ-state generation.} (a) Deterministic single-photon source (SPS): An on-demand quantum-dot single-photon source is actively demultiplexed and routed through a linear-optical circuit, where conditional measurements generate a three-photon GHZ state. (b) Heralded SPS: A large-scale silicon-photonic circuit integrates coherently pumped SFWM photon-pair sources with programmable linear optics, enabling multipartite entanglement through interference between indistinguishable photon-generation pathways. Panels (a) and (b) are adapted from Refs.~\cite{maring_versatile_2024,bao_very-large-scale_2023}, respectively.}
\label{fig:experimental-seed-generation}
\end{figure*}

Fig.~\ref{fig:experimental-seed-generation} illustrates these approaches through the generation of GHZ states. With quantum dots, photons are emitted one after another by the same dot. Fast synchronized switches convert this temporal sequence into separate spatial modes, a step known as active demultiplexing. The photons then interfere in a linear-optical network, with selected detection events heralding the preparation of a three-photon GHZ state~\cite{maring_versatile_2024}. In the integrated silicon approach, coherently pumped SFWM sources generate photon pairs in several optical pathways. Interference between indistinguishable generation processes then produces the desired multipartite correlations directly within the photonic circuit~\cite{bao_very-large-scale_2023,silverstone_qubit_2015}.

\subsection{Resource Overhead of All-Photonic Generation}

The resource-state generators described above can require a very large number of physical source modules because photon-generation inefficiency and probabilistic fusion losses accumulate through the preparation hierarchy~\cite{li_resource_2015,wein_minimizing_2024}. The overhead depends strongly on both the probability of supplying a photon when required and the efficiency with which these photons can be assembled into the target resource state~\cite{bonneau_effect_2015,meyer-scott_single-photon_2020,wein_minimizing_2024}.

\begin{figure}[!t]
    \centering
    \includegraphics[width=\columnwidth]{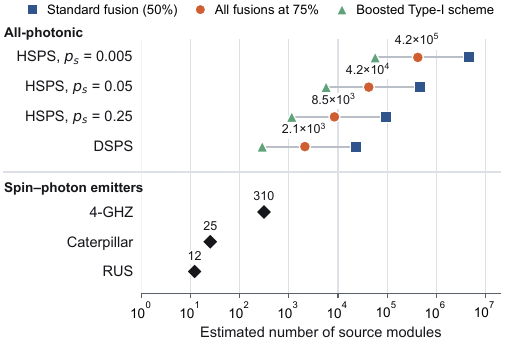}
    \captionsetup{justification=justified,singlelinecheck=false}
    \caption{\textbf{Resource overhead for photonic resource-state generation.}
    Estimated number of source modules required to generate a 24-photon
    $\{2,2\}$ Shor-encoded 6-ring resource state for representative source
    architectures and fusion strategies. For heralded single-photon sources
    (HSPSs), increasing the generation probability substantially reduces
    the required multiplexing overhead, while deterministic single-photon
    sources (DSPSs) remove the probabilistic source-generation step. 
    Standard fusion is compared with boosting all fusions to $75\%$ and with a boosted Type-I scheme that also uses $75\%$ Type-II fusion.
    The 4-GHZ and caterpillar approaches use coherent spin--photon emitters to generate entangled photonic states and assume $75\%$ fusion, while the repeat-until-success (RUS) approach additionally uses heralded entangling operations between stationary spins. Data are from Ref.~\cite{wein_minimizing_2024}. The boosted Type-I values are adapted from Ref.~\cite{melkozerov_single-photon-boosted_2026}.}
    \label{fig:resource-overhead}
\end{figure}

Fig.~\ref{fig:resource-overhead} compares the estimated resources required to generate the same 24-photon $\{2,2\}$ Shor-encoded 6-ring state under several source assumptions. We focus here on heralded single-photon sources (HSPSs) and deterministic single-photon sources (DSPSs), which remain entirely photonic at the resource-generation level~\cite{wein_minimizing_2024}. If every fusion in the preparation is boosted to a success probability of $75\%$, an HSPS with generation probability $p_s=0.005$ requires approximately $4.23\times10^5$ source modules. Increasing $p_s$ to $0.25$ reduces this requirement to $8.47\times10^3$. Replacing the probabilistic source with a deterministic single-photon source reduces the estimate further to approximately $2.12\times10^3$ modules~\cite{wein_minimizing_2024}. With standard, unboosted fusion, each of these counts is about an order of magnitude larger.

These estimates do not mean that deterministic sources are always the better choice. Heralded nonlinear sources based on waveguides or microring resonators are comparatively simple photonic structures and are naturally compatible with lithographic fabrication and large-scale integration~\cite{silverstone_onchip_2014,wang_integrated_2020,meyer-scott_single-photon_2020}. Their principal disadvantage is probabilistic operation. Increasing the pump power raises the desired single-pair generation rate $p_s$ but also increases the probability of unwanted multipair events~\cite{migdall_tailoring_2002,eisaman_single-photon_2011,meyer-scott_single-photon_2020,bonneau_effect_2015}. Spatial and temporal multiplexing can partly compensate by routing successful heralded events toward a common output~\cite{migdall_tailoring_2002,collins_integrated_2013,kaneda_time-multiplexed_2015,xiong_active_2016}.  Deterministic emitters such as quantum dots eliminate the probabilistic generation step but are harder to engineer. High extraction efficiency, low multiphoton emission, spectral stability, and high photon indistinguishability must all be achieved in the same device~\cite{somaschi_nearoptimal_2016,ding_ondemand_2016,senellart_high-performance_2017,ollivier_reproducibility_2020,tomm_bright_2021}. The two source types also use the loss budget differently. In a heralded source, a failed generation attempt is detected and discarded, so it adds multiplexing overhead rather than photon loss. A deterministic source provides no such herald, and any failure to deliver a photon counts as loss. The per-photon loss threshold therefore applies to its end-to-end efficiency, which includes photon generation, collection, propagation, and detection~\cite{wein_minimizing_2024,chan_tailoring_2025}.

The overhead can also be reduced by raising the fusion success probability. Because fusion is repeated many times during preparation, even a modest improvement can substantially reduce the total number of attempts~\cite{li_resource_2015,wein_minimizing_2024,melkozerov_single-photon-boosted_2026}. Type-II fusion can be boosted by supplying additional photonic ancillas~\cite{grice_arbitrarily_2011,ewert_threequarter_2014}. In the Grice scheme~\cite{grice_arbitrarily_2011}, an ancillary Bell pair increases the Bell-measurement success probability from $50\%$ to $75\%$. This reduces the number of failed fusion attempts, but requires additional photons and resources to prepare the ancillary state~\cite{grice_arbitrarily_2011}.

Boosted Type-I fusion is an alternative. As noted above, Type-I fusion consumes only one photon when it succeeds, but its failure can do more damage to the input graph states~\cite{browne_resource-efficient_2005}. Melkozerov \textit{et al.}~\cite{melkozerov_single-photon-boosted_2026} recently showed that Type-I fusion can be boosted to $75\%$ using four ancillary single photons together with distillation in the limit of many rounds. For the 24-photon $\{2,2\}$ Shor-encoded 6-ring, their scheme requires approximately $2.9\times10^3$ input single photons on average, compared with approximately $2.1\times10^4$ for the construction of Wein \textit{et al.}~\cite{wein_minimizing_2024}. Both estimates assume $75\%$ success for all fusions. The reduction comes from a different assembly sequence, which starts from Bell states heralded with higher probability but needs more active routing~\cite{melkozerov_single-photon-boosted_2026}.

\subsection{Architectural Summary and Scalability Challenges}

All-photonic FBQC encodes physical qubits in single photons and computes by fusing small resource states into a three-dimensional network, whose parity checks implement codes such as the surface code. Local encoding, encoded fusion, and adaptive measurements raise the tolerable loss to several percent per photon, but they require larger resource states or fast feedforward. Whether FBQC can scale depends mainly on two quantities: the total loss each photon experiences between source and detector, and the rate and fidelity at which the factory supplies resource states~\cite{bartolucci_fusion-based_2023,wein_minimizing_2024,bartolucci_comparison_2025}.

\section{Matter--Photon Quantum Computing Architectures}
Matter--photon architectures introduce stationary quantum systems, such as electronic spins in quantum emitters, into the photonic processor~\cite{atature_material_2018,lodahl_interfacing_2015,reiserer_cavity-based_2015}. These systems provide capabilities that are difficult to obtain with linear optics alone, including coherent photon generation, quantum memory, and effective interactions between photons~\cite{gao_observation_2012,degreve_quantum-dot_2012,uppu_quantum-dot-based_2021,appel_coherent_2021,mukherjee_telecom_2023,gritsch_purcell_2023,antoniadis_cavity-enhanced_2023}. The main light--matter primitives used to realize these functions are summarized in Box~3.

The role of matter varies between architectures. It can generate the fault-tolerant resource directly, mediate entangling operations between photons, participate in a hybrid computational resource, or store and process the quantum information while photons provide non-local connectivity. This section follows these roles in order, from matter-assisted photonic resource generation to architectures in which stationary matter qubits carry the computation.

\begin{architecturebox}[BOX 3 | Light--matter primitives for photonic quantum computing]
The architectures in this section use two light--matter primitives. In a coherent spin--photon interface, a stationary qubit retains quantum coherence across successive photon-emission cycles, allowing the generation of entangled photonic states. Alternatively, a matter system can mediate an effective interaction between photons through its nonlinear optical response, without necessarily storing the computational state~\cite{lodahl_interfacing_2015,reiserer_cavity-based_2015,atature_material_2018}.

\boxtitle{Coherent spin--photon interface.}
A quantum emitter can coherently entangle a stationary spin with an emitted photonic qubit~\cite{gao_observation_2012,degreve_quantum-dot_2012,appel_entangling_2022}. Panel (a) represents this process at the circuit level as a CNOT-like controlled emission~\cite{lindner_proposal_2009,economou_optically_2010}. Panel (b) illustrates the underlying spin-dependent optical transitions. Depending on the emitter and excitation scheme, the spin can become entangled with the polarization, frequency, or time-bin degree of freedom of the emitted photon, or with photon number~\cite{lodahl_interfacing_2015,reiserer_quantum_gate_2014,appel_coherent_2021,degreve_quantum-dot_2012,appel_entangling_2022}.

{\centering\nobreak\vspace{3pt}
\panel[CNOT-like controlled emission]{a}{0.5\linewidth}{\includegraphics{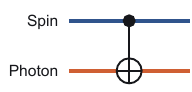}}\hfill
\panel[Spin-selective transition]{b}{0.47\linewidth}{\includegraphics{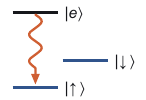}}\\[4pt]
\panel[Graph picture spin-photon interface]{c}{\linewidth}{\includegraphics{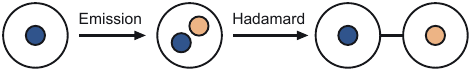}}
\par}\vspace{5pt}

In this picture, the emission acts as a CNOT gate, with the spin as the control and the photon, initially in $|0\rangle$, as the target,

\[
\bigl(\alpha|{\uparrow}\rangle+\beta|{\downarrow}\rangle\bigr)|0\rangle
\;\xrightarrow{\;\mathrm{CNOT}\;}\;
\alpha|{\uparrow}\rangle|0\rangle+\beta|{\downarrow}\rangle|1\rangle .
\]

Here, $|0\rangle$ and $|1\rangle$ are the two logical states of the photonic qubit.

The spin remains coherent after emission and can be reused to entangle successive photons. Panel (c) illustrates this process using a graph-state representation, where the blue and orange nodes represent the stationary spin and emitted photons, respectively, and the connecting lines represent entangling links. Spin rotations, such as the Hadamard operation shown, modify the entanglement structure generated during successive emission cycles. Depending on the control sequence, repeated emission and spin rotation can generate photonic GHZ, cluster, and more general graph states~\cite{lindner_proposal_2009,schwartz_deterministic_2016,gimeno-segovia_deterministic_2019,cogan_deterministic_2023,meng_deterministic_2024}. The stationary spin thus acts as both a photon source and a quantum memory connecting successive emission cycles.

\boxtitle{Matter-mediated optical interaction.}
{\centering\nobreak\vspace{3pt}
\begin{minipage}[t]{0.54\linewidth}\vspace{0pt}
\panel[Circuit photonic CZ-gate]{a}{\linewidth}{\includegraphics{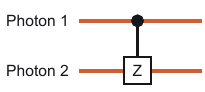}}\\[8pt]
\panel[Spin-photon interface in an optical cavity]{b}{\linewidth}{\includegraphics{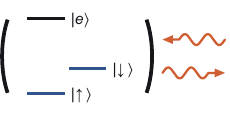}}
\end{minipage}\hfill
\panel[Dual-rail encoding CZ-gate]{c}{0.44\linewidth}{\includegraphics{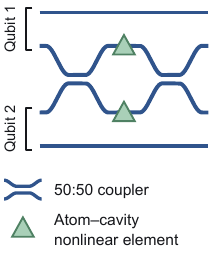}}
\par}\vspace{5pt}

A second approach uses matter to mediate an effective interaction between photons. Strong coupling between light and a quantum emitter in an optical cavity, as illustrated in panel (b), can produce an optical response in which the phase acquired by light depends on the spin state of the emitter~\cite{duan_scalable_2004,tiecke_nanophotonic_2014}. For example, when an optical transition associated with the spin-up state is resonant with the cavity, an incident photon can acquire a different phase than when the emitter is in the spin-down state. Such light--matter interactions can be used to engineer effective photon--photon nonlinearities~\cite{turchette_measurement_1995,fushman_controlled_2008,volz_nonlinear_2014}. An idealized example is the nonlinear sign shift

\[
|0\rangle\rightarrow|0\rangle,\qquad
|1\rangle\rightarrow|1\rangle,\qquad
|2\rangle\rightarrow-|2\rangle.
\]

Here, $|n\rangle$ denotes a Fock state containing $n$ photons in the optical mode. This operation leaves the vacuum and single-photon components unchanged while introducing a $\pi$ phase shift on the two-photon component~\cite{knill_scheme_2001,volz_nonlinear_2014}.

Such nonlinear interactions can be used to implement entangling gates between photonic qubits. Panel (c) illustrates a possible implementation in dual-rail encoding, where each qubit consists of a single photon distributed between two optical modes, represented by the two parallel lines. Photons propagate from left to right through beam splitters and nonlinear elements. Interference allows the photon-number-dependent phase shifts to produce an effective controlled-phase operation,

\[
|q_1q_2\rangle
\longrightarrow
(-1)^{q_1q_2}|q_1q_2\rangle,
\]

where $q_1,q_2\in\{0,1\}$ denote the logical states of the two photonic qubits. Only the $|11\rangle$ component acquires a minus sign, corresponding to the controlled-$Z$ ($CZ$) gate shown in panel (a)~\cite{duan_scalable_2004,hacker_photon-photon_2016}.

Strong cavity-mediated phase shifts and deterministic or near-deterministic light--matter gates have been demonstrated in several cavity-QED platforms~\cite{reiserer_quantum_gate_2014,tiecke_nanophotonic_2014,volz_nonlinear_2014,hacker_photon-photon_2016}. Unlike in the coherent spin--photon interface above, the matter system does not need to retain quantum information between operations and ideally returns to its initial state after each interaction.
\end{architecturebox}

\subsection{Spin-Assisted Resource-State Generation for FBQC}

The first use of matter is to replace the photon sources of Sec.~II with quantum emitters that carry a spin, while the rest of the FBQC architecture stays the same. Because the spin remains coherent from one emission to the next, the emitted photons are entangled with one another (Box~3). A single emitter can thus produce small graph states directly, without any fusion. Examples are GHZ, linear-cluster, and caterpillar states~\cite{lindner_proposal_2009,economou_optically_2010,schwartz_deterministic_2016,gimeno-segovia_deterministic_2019,tiurev_high-fidelity_2022,appel_entangling_2022,cogan_deterministic_2023,coste_high-rate_2023,meng_deterministic_2024}.

\begin{figure}[!t]
\centering
\panel{a}{\columnwidth}{\includegraphics[width=\linewidth]{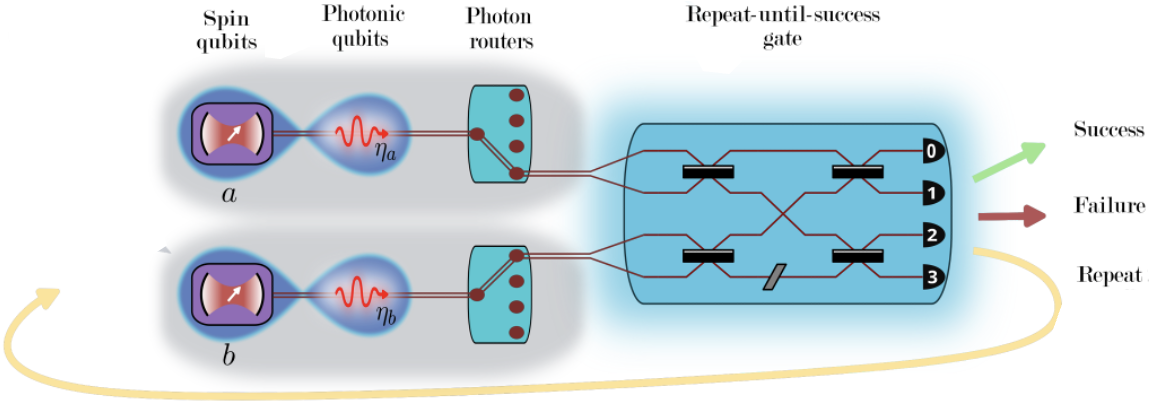}}\\[8pt]
\panel{b}{\columnwidth}{\includegraphics[width=0.84\linewidth]{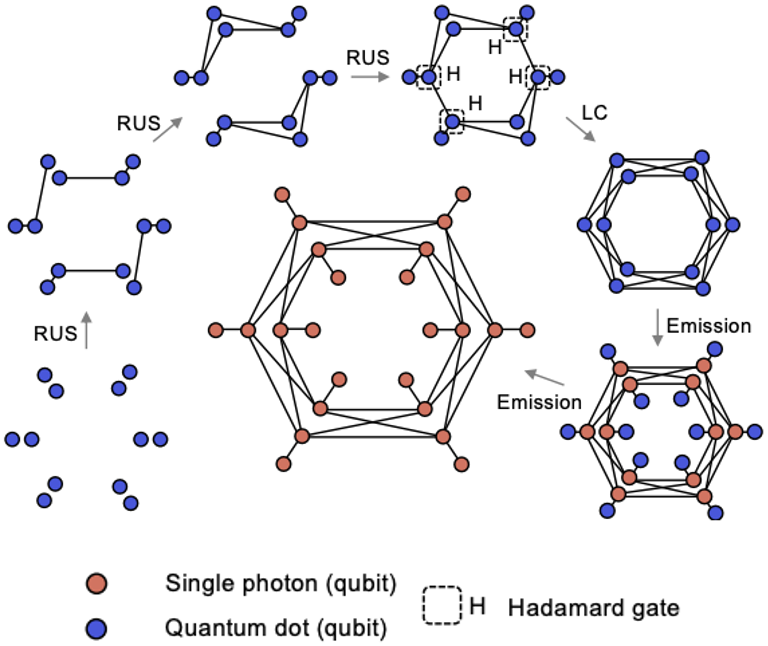}}
\caption{\textbf{Spin-assisted generation of an FBQC resource state.} (a) Quantum emitters provide coherent spin--photon interfaces, while optical interference, measurement, and feedforward implement repeat-until-success (RUS) entangling operations between stationary spins. Failed attempts can be repeated because the quantum information remains stored in the spins. (b) The target graph state is first constructed between matter qubits through RUS operations and local gates. Its connectivity is then transferred to photons through sequential emission, producing the photonic resource state required by the downstream FBQC architecture. Panels (a) and (b) are adapted from Refs.~\cite{gliniasty_spin-optical_2024} and~\cite{wein_minimizing_2024}, respectively.}
\label{fig:spin-assisted-rsg}
\end{figure}

Larger resource states, such as the encoded 6-ring, require several emitters. They can be constructed using \textit{repeat-until-success} (RUS) entangling operations between stationary spins, as illustrated in Fig.~\ref{fig:spin-assisted-rsg}~\cite{lim_repeat-until-success_2005,barrett_efficient_2005,duan_efficient_2005,wein_minimizing_2024}. Photons emitted by different sources are interfered and measured to establish entanglement between their spins. Because the quantum information remains stored in the stationary spins, unsuccessful entangling attempts can be repeated without discarding the entire resource state. Once the desired spin graph has been prepared, its entanglement structure is transferred to photons through sequential emission~\cite{lindner_proposal_2009,wein_minimizing_2024,meng_temporal_2025}.

RUS greatly reduces the number of sources. As shown in Sec.~II.D and Fig.~\ref{fig:resource-overhead}, all-photonic approaches based on deterministic single-photon sources (DSPS) or heralded single-photon sources (HSPS) require large numbers of physical sources and extensive multiplexing to overcome probabilistic photonic fusion. With RUS, the same 24-photon Shor-encoded 6-ring resource can be generated using only 12 deterministic spin--photon emitters~\cite{wein_minimizing_2024}. The probabilistic step now acts on stationary spins, where failed attempts can be repeated before the final photons are emitted.

Connecting separate emitters through optical links also helps with fabrication yield. Quantum emitters vary from device to device, and some do not meet the required specifications. Because the emitters can be fabricated and characterized independently, the good ones can be selected and connected, and the defective ones bypassed. The connectivity of the spin graph can likewise be modified without redesigning the photon source itself, making the same basic hardware compatible with different photonic resource states~\cite{wein_minimizing_2024}.

The cost is time and a more demanding spin--photon interface. Each failed RUS attempt extends the time for which the partially constructed spin graph must remain coherent and places corresponding demands on spin control and feedforward speed~\cite{lim_repeat-until-success_2005,barrett_efficient_2005,wein_minimizing_2024}. The entangling operations also do not disappear. Many photonic fusions are replaced by repeated spin--photon interactions whose fidelity depends on photon indistinguishability and the quality of the matter--photon interface~\cite{uppu_quantum-dot-based_2021,appel_coherent_2021,appel_entangling_2022,cogan_deterministic_2023,coste_high-rate_2023,meng_deterministic_2024}. The resource counts in Fig.~\ref{fig:resource-overhead} do not include these errors, and it remains to be shown that the large reduction in hardware survives realistic spin and optical errors~\cite{wein_minimizing_2024}.

\subsection{Tailoring FBQC to Sequential Emitters}

A sequential emitter generates photons one after another, producing photonic chains with a well-defined temporal order. The fusion network can be chosen to match this native structure, and Floquet codes are well suited to this approach~\cite{hastings_dynamically_2021,gidney_fault-tolerant_2021,davydova_floquet_2023,kesselring_anyon_2024}.

The difference from a conventional stabilizer code, such as the surface code, is illustrated by how syndrome information is obtained. In the surface code, a fixed set of stabilizers, typically weight four in the bulk, is repeatedly measured during every error-correction cycle. In a Floquet code, the directly measured checks are instead low-weight, typically two-qubit parity measurements, and the set of checks changes periodically in time. The stabilizer information needed for error correction is then reconstructed from measurement outcomes collected over successive rounds~\cite{hastings_dynamically_2021,gidney_fault-tolerant_2021,gidney_benchmarking_2022,davydova_floquet_2023}.

Sequential emitters suit these codes because they naturally produce part of the required structure. In the measurement-based picture, successive rounds of error correction are stacked along the time axis of a three-dimensional cluster state~\cite{bolt_foliated_2016,paesani_high-threshold_2023}. A quantum emitter provides the links along this axis by itself, since repeated spin rotations and photon emissions produce a one-dimensional cluster state ordered in time~\cite{lindner_proposal_2009,pichler_universal_2017,li_photonic_2022,shi_deterministic_2021,michaels_multidimensional_2021}. Only the links between neighboring chains remain to be made, by fusing photons emitted at the same time by different emitters.

\begin{figure*}[!t]
\centering
\panel{a}{0.325\textwidth}{\includegraphics[width=\linewidth]{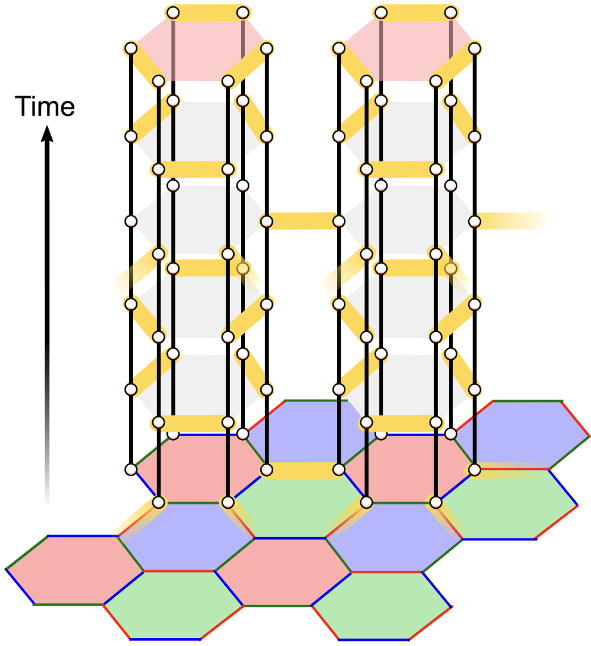}}\hfill
\panel{b}{0.66\textwidth}{\hspace*{16pt}\includegraphics[width=\dimexpr\linewidth-16pt\relax]{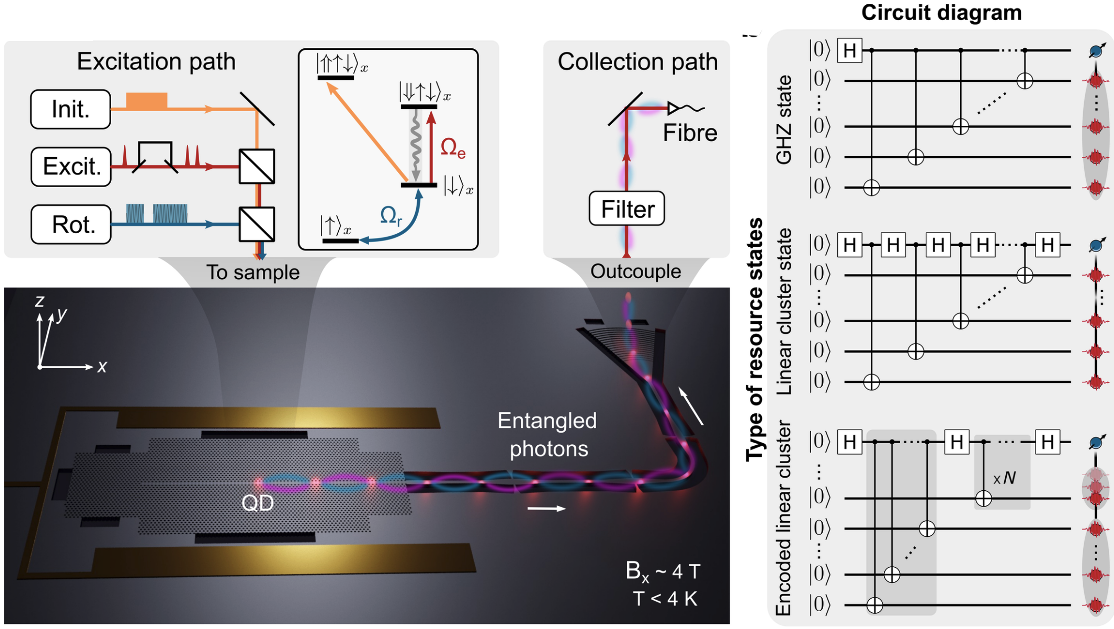}}
\caption{\textbf{Emitter-native fusion-based quantum computation.}  (a) Spacetime structure of the fusion network based on the Floquet color code. Sequential emitters generate one-dimensional photonic chains along the temporal direction, while fusion measurements between photons emitted at the same time by neighboring sources establish the transverse connectivity required to build the higher-dimensional fusion network. (b) Physical implementation with a coherently controlled quantum emitter. Optical excitation, spin rotations, and photon collection generate sequential spin--photon entanglement, while different control sequences produce GHZ, linear-cluster, and locally encoded cluster resource states. Panels (a) and (b) are adapted from Ref.~\cite{chan_practical_2026}.}
\label{fig:ffcc}
\end{figure*}

Chan \textit{et al.}~\cite{chan_tailoring_2025} proposed an emitter-native architecture of this type, based on the Floquet color code~\cite{paesani_high-threshold_2023} (Fig.~\ref{fig:ffcc}). Many emitters generate chains in parallel, and photons produced during the same clock cycle are fused between neighboring chains. The fault-tolerant resource is built continuously as photons are emitted, avoiding a separate stage in which large photonic resource states must first be assembled, stored, and routed into the computational network~\cite{chan_tailoring_2025,lobl_loss-tolerant_2024}.

This greatly simplifies the photonic network. Because neighboring emitters emit at the same time, photons can be fused as they are produced without long fiber-delay lines or large multiplexing networks. In the proposed quantum-dot implementation, each photon traverses only five active phase shifters and six to eight passive  splitters; with excitation-based feedback, this is reduced to four active phase shifters and five to seven beam splitters~\cite{chan_practical_2026}.

For a code distance $d$, the architecture requires $6d^2$ quantum emitters, and the numbers of detectors, phase shifters, and beam splitters also grow as $d^2$~\cite{chan_practical_2026}. A distance-3 implementation has an estimated cycle time of approximately $6~\mu\mathrm{s}$, comparable in order of magnitude to error-correction cycle times in superconducting quantum processors. To reach a logical error rate of approximately $10^{-6}$, the authors estimate a code distance of $d\approx16$, corresponding to $6d^2=1536$ emitters per logical qubit. This estimate assumes photon loss at $30\%$ of its threshold and all other errors at $4\%$ of theirs.

With encoded fusions repeated up to ten times until success, the architecture tolerates approximately $8\%$ photon loss~\cite{chan_tailoring_2025}. This value covers the whole path of the photon, including its extraction from the quantum dot, its coupling into the fiber and the chip, propagation, and detection. When a photon is lost, the spin itself can be excited again and reused, but the outcome of the fusion is erased~\cite{chan_practical_2026}. The end-to-end efficiency must therefore still exceed $92\%$. For comparison, the best quantum-dot source to date delivers $71.2\%$ of its photons into a fiber~\cite{ding_high-efficiency_2025}. Photon loss is not the only significant limitation. At the operating point assumed above, photon loss and distinguishability between emitters contribute almost equally to the logical error rate, with approximately $33\%$ and $31\%$ of the error budget, respectively~\cite{chan_practical_2026}. Distinguishability between photons from the same emitter contributes approximately $13\%$ and spin depolarization $11\%$, while branching and blinking make smaller contributions. For these architectures, photon indistinguishability matters as much as optical loss.

\subsection{Matter-Mediated Cluster-State Computation}

\subsubsection{Nonlinear GHZ-measurement-based photonic computation}

Matter-mediated optical nonlinearities can overcome the probabilistic nature of linear-optical Bell measurements~\cite{duan_scalable_2004,tiecke_nanophotonic_2014,hacker_photon-photon_2016,reiserer_cavity-based_2015}. Ostmann \textit{et al.}~\cite{ostmann_nonlinear_2026} exploit this capability in an architecture based on atomic ensembles coupled to optical cavities. The scheme can be viewed as a nonlinear variant of FBQC. In conventional linear-optical FBQC, two-qubit Bell measurements succeed only probabilistically. The resulting fusion failures must be accommodated through larger resource states, boosted measurements, encoding, or adaptive fusion strategies~\cite{calsamiglia_maximum_2001,grice_arbitrarily_2011,bombin_increasing_2023,bartolucci_fusion-based_2023,bartolucci_comparison_2025}.

\begin{figure}[!t]
\centering
\panel{a}{\columnwidth}{\includegraphics[width=0.8\linewidth]{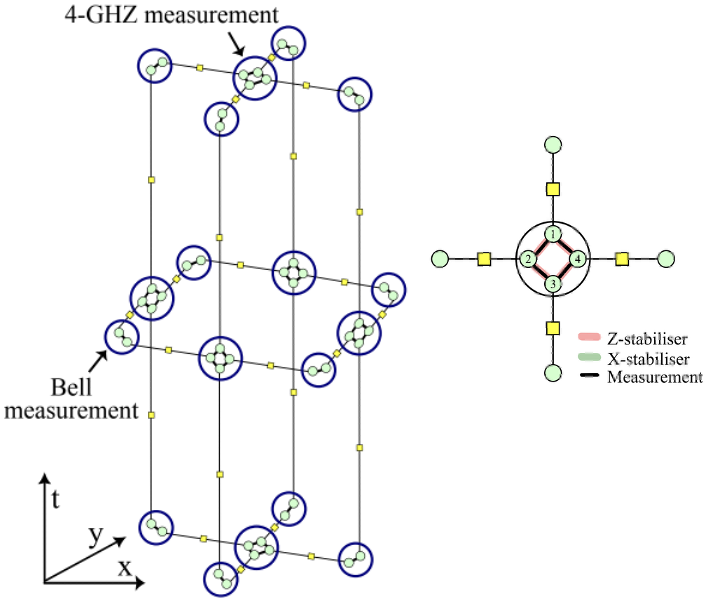}}\\[8pt]
\panel{b}{\columnwidth}{\includegraphics[width=\linewidth]{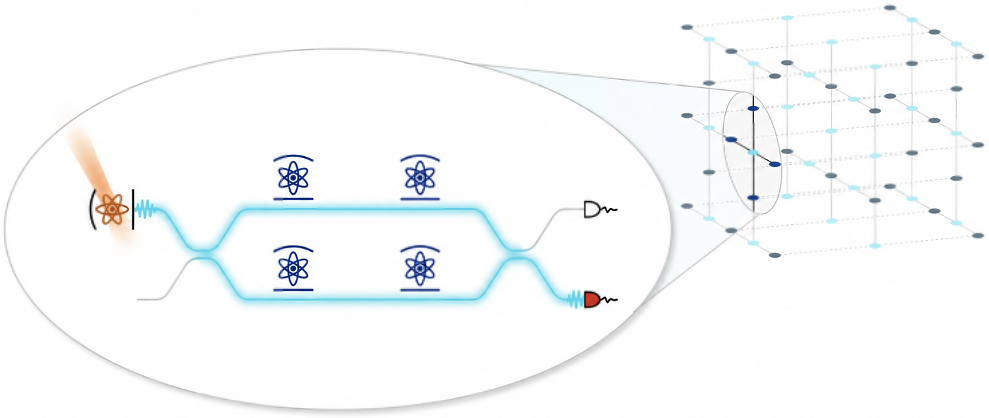}}
\caption{\textbf{Matter-mediated cluster-state computation.}
(a) Small encoded two-chain resource states are connected through near-deterministic four-qubit GHZ measurements, progressively generating the three-dimensional Raussendorf--Harrington--Goyal (RHG) lattice.
(b) In the compound architecture, flying photons sequentially interact with stationary matter qubits to generate a bipartite RHG lattice in which both photons and matter form part of the computational resource.
Panels (a) and (b) are adapted from Refs.~\cite{ostmann_nonlinear_2026,arwas_blueprint_2026}, respectively.}
\label{fig:matter_cluster}
\end{figure}

Instead of first preparing highly connected photonic resource states, the architecture begins with simple encoded two-qubit linear clusters, termed \textit{two-chains}~\cite{ostmann_nonlinear_2026}. These resources are then connected through four-qubit GHZ measurements [Fig.~\ref{fig:matter_cluster}(a)]. Each GHZ measurement is decomposed into four pairwise Bell measurements arranged cyclically between the inputs. This construction would be inefficient with ordinary linear-optical Bell measurements, because failure of the constituent measurements would strongly suppress the probability of obtaining the complete GHZ information. The cavity-mediated interaction instead makes the Bell measurements near deterministic, allowing the more complex multipartite measurement to serve directly as the fusion primitive. Closely related cavity-QED experiments have demonstrated the underlying nonlinear operations, including conditional phase shifts, nondestructive photon detection, and photon--photon or photon-mediated gates~\cite{reiserer_nondestructive_2013,tiecke_nanophotonic_2014,hacker_photon-photon_2016,welte_photon-mediated_2018}.

Repeated GHZ measurements progressively assemble the three-dimensional cluster state that implements the surface code (Box~1), known as the Raussendorf--Harrington--Goyal (RHG) lattice~\cite{raussendorf_fault-tolerant_2006,raussendorf_topological_2007}. Eliminating intrinsic fusion failure also improves the loss tolerance. To introduce additional redundancy, each photonic qubit of the two-chain can be encoded using a quantum parity-check code (QPC), a generalized Shor encoding in which the logical qubit is distributed over multiple blocks of physical photons. For the 32-photon rotated QPC$(4,2)_2$-encoded two-chain, Ostmann \textit{et al.}~\cite{ostmann_nonlinear_2026} obtain a photon-loss threshold of approximately $11.5\%$ without measurement adaptivity, assuming ideal optical nonlinearities. For comparison, the 24-photon $\{2,2\}$-encoded 6-ring linear-optical FBQC architecture reaches approximately $7.5\%$ with exposure-based adaptive fusion~\cite{bartolucci_comparison_2025,bombin_increasing_2023}. The threshold is higher because the photonic redundancy no longer has to cover intrinsic fusion failure and can be devoted mainly to loss.

\subsubsection{Compound photon--matter cluster-state computation}

Matter qubits can also be part of the computational state itself. Arwas \textit{et al.}~\cite{arwas_blueprint_2026} propose an RHG lattice in which some of the qubits are photons and the others are stationary atoms in optical cavities. Each photon travels through several cavities, where near-deterministic $CZ$ gates link it to the atoms, and is then measured [Fig.~\ref{fig:matter_cluster}(b)]. Probabilistic photon--photon fusion is no longer needed. The main ingredients, deterministic photon sources, atom--photon interfaces, and photon-mediated gates, have been demonstrated in cavity-QED experiments~\cite{mckeever_deterministic_2004,ritter_elementary_2012,reiserer_cavity-based_2015,welte_photon-mediated_2018,daiss_quantum-logic_2021}.

The lattice is built progressively, so each atom can be measured, reset, and reused. A distance-$d$ code then requires only $O(d^2)$ active atoms at any given time, or $O(d)$ if the photons are stored in longer delay lines~\cite{arwas_blueprint_2026}.

The main limitation is photon loss. A photon lost along its path leaves an unknown subset of links unformed and creates correlated errors on neighboring atoms. Simulations that include this effect give a loss threshold of approximately $2.6\%$ per physical gate, equivalent to about $15\%$ over the full photon trajectory~\cite{arwas_blueprint_2026}. Scaling also requires atoms that stay coherent until they are measured, and large arrays of uniform, efficient light--matter interfaces~\cite{reiserer_cavity-based_2015}.

\subsection{Spin--Optical Quantum Computing and Photonic Interconnects}

Spin--optical quantum computing (SPOQC) follows the circuit-based model. Quantum information is stored in stationary spin qubits and processed through a sequence of gates, as in other matter-qubit processors. The difference is that photons are used to perform non-local gates between spins that do not interact directly~\cite{monroe_large_2014,nickerson_freely_2014,nemoto_photonic_2014,gliniasty_spin-optical_2024}. To connect two spins, each one emits a photon, and the two photons interfere and are measured. A successful outcome heralds an entangling operation between the two spins, however far apart they are. If both photons are detected but the outcome does not entangle the spins, the operation is simply repeated~\cite{lim_repeat-until-success_2005,barrett_efficient_2005,bernien_heralded_2013,hucul_modular_2015}. The computational state remains stored in the spins throughout this process. These non-local gates are then used to perform the parity checks required for error correction.

Photon loss has a different consequence here than in an all-photonic architecture. Losing a photon does not remove a data qubit, but its effect depends on the protocol. If entanglement is first established between dedicated communication spins, a lost photon only means that the attempt must be repeated while the data are held in memory. Loss then reduces the entanglement-generation rate and increases the required memory time~\cite{nickerson_freely_2014,humphreys_deterministic_2018}. If the gates act directly on the computational spins, as in the SPOQC architecture, a lost photon ends the gate and leaves a heralded phase error on both spins.

The main architectural advantage of photonic interconnects is that they remove the restriction to nearby spin--spin interactions~\cite{monroe_large_2014,nickerson_freely_2014,nemoto_photonic_2014,pompili_realization_2021}. In the surface code, error-correction measurements involve neighboring qubits on a two-dimensional lattice. This local connectivity simplifies the hardware but results in a low \textit{encoding rate}, the ratio of logical to physical qubits, so many physical qubits are needed to protect each logical qubit. Quantum low-density parity-check (qLDPC) codes use sparse parity checks and can achieve higher encoding rates, but their implementation may require interactions between physically distant qubits~\cite{tillich_quantum_2014,panteleev_almost-linear_2022,panteleev_asymptotically_2022}. Optical interconnects provide a way to perform these non-local parity checks without requiring direct long-range coupling between the spins~\cite{gliniasty_spin-optical_2024,simmons_scalable_2024}.

\begin{figure}[!t]
\centering
\panel{a}{\columnwidth}{\includegraphics[width=0.70\linewidth]{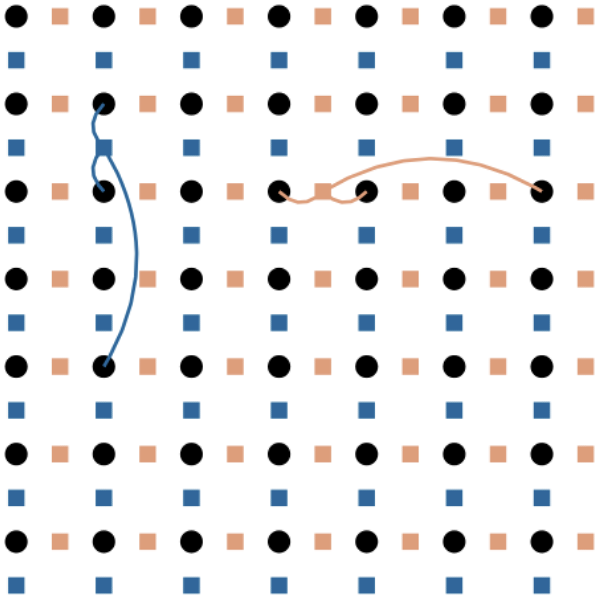}}\\[22pt]
\panel{b}{\columnwidth}{\includegraphics[width=1.0\linewidth]{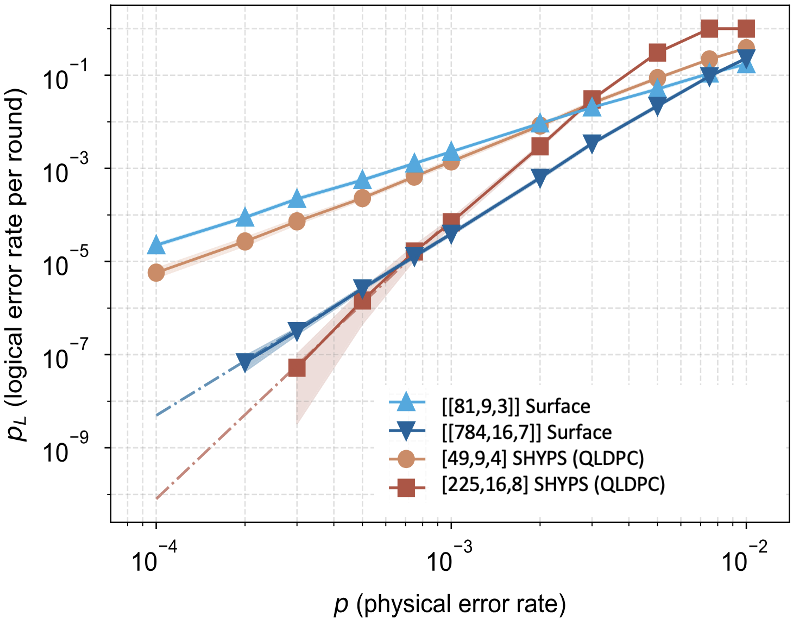}}
\caption{\textbf{Non-local connectivity in spin--optical quantum computing.} (a) Representative parity-check connectivity between matter qubits. Black circles denote data qubits, while orange and blue squares denote auxiliary qubits used to measure $X$- and $Z$-type gauge operators, respectively. Each connection represents a required CNOT interaction between an auxiliary and a data qubit. Surface-code checks involve only nearby qubits on a two-dimensional lattice, whereas qLDPC codes can require connections between physically distant qubits. Photonic interconnects can provide these non-local interactions through remote spin entanglement~\cite{gliniasty_spin-optical_2024,tillich_quantum_2014,panteleev_asymptotically_2022,malcolm_computing_2026}. (b) Logical error rates for representative surface-code and SHYPS qLDPC memories. The notation $[[n,k,d]]$ denotes a code using $n$ physical qubits to encode $k$ logical qubits with code distance $d$. The $[[225,16,8]]$ SHYPS code encodes the same 16 logical qubits as the $[[784,16,7]]$ surface code using 225 rather than 784 physical qubits, while achieving comparable or lower logical error rates in the low-error regime. Adapted from Ref.~\cite{malcolm_computing_2026}.}
\label{fig:soqc}
\end{figure}

The potential reduction in hardware overhead is illustrated in Fig.~\ref{fig:soqc}. A $[[784,16,7]]$ surface code uses 784 physical qubits to encode 16 logical qubits with distance 7. The $[[225,16,8]]$ Subsystem Hypergraph Product Simplex (SHYPS) qLDPC code encodes the same 16 logical qubits using only 225 physical qubits and has a larger code distance, $d=8$, so more physical errors are needed to cause a logical error~\cite{malcolm_computing_2026}. It also achieves comparable or lower logical error rates in the low-error regime. In this example, the qLDPC code reduces the physical-qubit count by a factor of $3.5$ for the same number of encoded logical qubits~\cite{malcolm_computing_2026}.

The key hardware requirement is a spin--photon interface that can generate remote entanglement on a timescale shorter than the relevant spin-memory coherence time~\cite{bernien_heralded_2013,kalb_entanglement_2017,humphreys_deterministic_2018,pompili_realization_2021}. Silicon provides one example. T centers combine optically active electron spins with nearby nuclear-spin memories and can be integrated with silicon photonics~\cite{bergeron_silicon_2020,higginbottom_optical_2022,higginbottom_memory_2023,simmons_scalable_2024}. Remote electron spins in separate photonic modules have already been entangled through optical fiber. Nuclear spins with coherence times of approximately $220~\mathrm{ms}$ have also been used to store quantum information and demonstrate a proof-of-principle teleported CNOT between remote memories~\cite{photonic_distributed_2024}.

A key requirement for interference-based remote entanglement is the indistinguishability of photons emitted by different modules. Spectral variations between color centers can introduce frequency differences between emitted photons, reducing interference visibility and entanglement fidelity. Restricting the detection coincidence window can mitigate this effect, but at the cost of a lower entanglement generation rate. This increases the average number of attempts needed to establish remote entanglement and places greater demands on spin-memory coherence times. Spectral tuning or frequency conversion can help. Scaling such systems requires low optical loss, high photon indistinguishability, efficient remote entanglement generation, and long-lived spin memories~\cite{humphreys_deterministic_2018,pompili_realization_2021,simmons_scalable_2024}.

\subsection{Architectural Trade-Offs and Scaling}

Matter--photon architectures use matter for different purposes, and each use brings its own hardware requirement. Spin-assisted generation (Sec.~III.A) needs far fewer sources but longer coherence times. Emitter-native networks (Sec.~III.B) avoid resource-state factories but need uniform emitters. Matter-mediated schemes (Sec.~III.C) avoid probabilistic fusion but need a strong, low-loss light--matter interaction. Spin--optical processors (Sec.~III.D) store no data in photons but need fast remote entanglement~\cite{wein_minimizing_2024,chan_tailoring_2025,ostmann_nonlinear_2026,arwas_blueprint_2026,gliniasty_spin-optical_2024}. Table~\ref{tab:matter_tradeoffs} summarizes these gains and constraints.

Many of the required primitives have been demonstrated individually. A fault-tolerant processor needs them to work together, reproducibly, across a large number of devices~\cite{awschalom_quantum_2018,elshaari_hybrid_2020,awschalom_development_2021,moody_roadmap_2022}. Choices in materials, nanofabrication, integrated photonics, quantum control, and error correction then have to be made together~\cite{elshaari_hybrid_2020,moody_roadmap_2022}. We expect the most scalable architecture to be the one whose error-correcting code best tolerates the errors that its matter--photon interface actually produces.

\begin{table*}[!t]
\centering

\small

\setlength{\tabcolsep}{5pt}
\renewcommand{\arraystretch}{1.15}

\begin{tabular}{
p{0.22\textwidth}
p{0.35\textwidth}
p{0.35\textwidth}
}

\toprule

\raggedright\textbf{Architecture} &
\raggedright\textbf{Architectural gain} &
\raggedright\textbf{Dominant constraint} \tabularnewline

\midrule

\raggedright Spin-assisted RSG~\cite{wein_minimizing_2024}
&
\raggedright Removes large multiplexed resource-state factories
&
\raggedright RUS latency and spin--photon interface fidelity
\tabularnewline[1mm]

\raggedright Emitter-native FBQC~\cite{chan_tailoring_2025}
&
\raggedright Direct generation of fault-tolerant photonic resources
&
\raggedright Emitter uniformity and correlated sequential errors
\tabularnewline[1mm]

\raggedright Nonlinear GHZ MBQC~\cite{ostmann_nonlinear_2026}
&
\raggedright Near-deterministic fusion with simpler resource states
&
\raggedright Fidelity and scalability of the nonlinear light--matter interaction
\tabularnewline[1mm]

\raggedright Compound photon--matter MBQC~\cite{arwas_blueprint_2026}
&
\raggedright Reusable cavity nodes and flexible photonic connectivity
&
\raggedright Optical loss accumulated over repeated photon--matter interactions
\tabularnewline[1mm]

\raggedright Spin--optical QC~\cite{gliniasty_spin-optical_2024}
&
\raggedright Non-local matter-qubit connectivity without photonic data storage
&
\raggedright Photon loss, and remote-entanglement rate relative to stationary-memory lifetime
\tabularnewline

\bottomrule

\end{tabular}

\caption{\textbf{Architectural trade-offs in matter--photon quantum computing.}
Introducing matter can simplify different parts of a photonic quantum processor, but the resulting architectures are limited by different physical requirements.}

\label{tab:matter_tradeoffs}

\end{table*}

\section{Continuous-Variable Photonic Architectures}

Measurement-based computation with continuous variables (CV) follows the same principle as its DV counterpart. A large entangled cluster state is first constructed and then consumed through local measurements~\cite{menicucci_universal_2006,gu_continuous-variable_2009}.

The difference lies in how quantum information is encoded and manipulated. CV architectures encode information in the continuous quadratures of bosonic optical modes~\cite{lloyd_quantum_1999,menicucci_universal_2006,gu_continuous-variable_2009}. This leads to a different set of physical primitives. Squeezed states serve as the elementary optical resources, and Gaussian transformations, such as beam splitting, phase shifting, and squeezing, act linearly on the field quadratures and preserve the Gaussian character of the quantum states. Homodyne detection replaces single-photon detection as the measurement. In particular, interfering squeezed optical modes on beam splitters allows entanglement to be generated deterministically~\cite{van_loock_building_2007,menicucci_graphical_2011}. These concepts and their relation to the DV picture are summarized in Box~4.

We first discuss how Gaussian CV cluster states can be generated and multiplexed at very large scale, then introduce bosonic encoding and GKP error correction, examine the generation of the non-Gaussian resource states required for fault-tolerant computation, and finally discuss architectures that combine Gaussian and GKP resources to reduce this overhead.

\begin{architecturebox}[BOX 4 | CV Cluster States]
\boxtitle{DV and CV cluster states.}
\begin{center}
\includegraphics{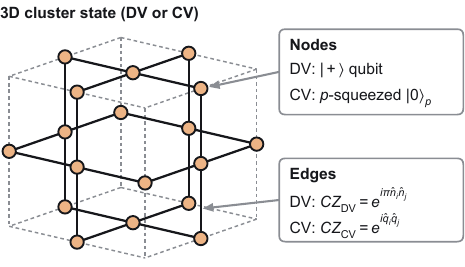}
\end{center}

Discrete-variable (DV) and continuous-variable (CV) cluster-state computation have a closely related structure. In both cases, quantum information is processed by preparing an entangled graph and subsequently measuring its nodes~\cite{raussendorf_measurement-based_2003,menicucci_universal_2006,gu_continuous-variable_2009,bourassa_blueprint_2021}. For the topological fault-tolerant architectures considered in this review, this resource takes the form of a three-dimensional cluster state~\cite{raussendorf_topological_2007,menicucci_fault-tolerant_2014,bourassa_blueprint_2021}. What changes between the DV and CV descriptions is the physical meaning of the nodes and edges. In the DV case, each node represents a qubit initialized in $|+\rangle$, as introduced in Box~2. In the CV case, the corresponding ideal node is a momentum eigenstate $|0\rangle_p$, approximated experimentally by a finitely $p$-squeezed optical mode~\cite{menicucci_universal_2006,van_loock_building_2007,gu_continuous-variable_2009}.

The main difference is the entangling operation. For two interacting rails of DV photonic qubits, an ideal controlled phase can be written as

\[
CZ_{\mathrm{DV}}=e^{i\pi\hat{n}_i\hat{n}_j},
\]

where $\hat{n}_i$ and $\hat{n}_j$ are the photon-number operators of the interacting optical modes. A $\pi$ phase is acquired only when both modes contain a photon~\cite{kok_linear_2007,shapiro_single-photon_2006}. This photon-number-dependent interaction is intrinsically nonlinear and is difficult to realize deterministically at the single-photon level. Measurement-induced and matter-mediated interactions can also produce the required entanglement~\cite{knill_scheme_2001,duan_scalable_2004,hacker_photon-photon_2016}.

For CV modes, the analogous graph-state entangling operation is

\[
CZ_{\mathrm{CV}}=e^{i\hat{q}_i\hat{q}_j},
\]

which transforms the quadratures according to $\hat{p}_i\rightarrow\hat{p}_i+\hat{q}_j, \hat{p}_j\rightarrow\hat{p}_j+\hat{q}_i,$ while leaving $\hat{q}_i$ and $\hat{q}_j$ unchanged~\cite{menicucci_universal_2006,gu_continuous-variable_2009,ukai_demonstration_2011}. The amplitude quadrature of each mode is thus imprinted onto the phase quadrature of the other. This operation is less demanding than its DV counterpart, because it is Gaussian and can be implemented deterministically using squeezed light and linear optics~\cite{van_loock_building_2007,menicucci_graphical_2011,weedbrook_gaussian_2012}.

\boxtitle{Gaussian generation of CV cluster entanglement.}
The required CV entanglement can be generated directly from squeezed optical modes~\cite{braunstein_quantum_2005,weedbrook_gaussian_2012}. As illustrated in the figure, interfering a $p$-squeezed mode and a $q$-squeezed mode on a balanced beam splitter produces a two-mode Einstein--Podolsky--Rosen (EPR) entangled state~\cite{furusawa_unconditional_1998,braunstein_quantum_2005}. A local phase rotation $R(\pi/2)$ on one output transforms this state into a form locally equivalent to a two-node CV cluster state~\cite{van_loock_building_2007}.

\begin{center}
\includegraphics{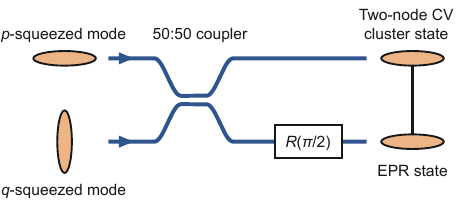}
\end{center}

In the ideal infinite-squeezing limit, the corresponding quadrature correlations are perfect. Finite squeezing leaves residual displacement noise, which ultimately sets the noise floor for CV cluster-state computation~\cite{menicucci_universal_2006,menicucci_fault-tolerant_2014}. The same operations can be repeated and multiplexed to produce large cluster states containing many optical modes~\cite{su_experimental_2007,yukawa_experimental_2008,yokoyama_ultra-large-scale_2013,asavanant_generation_2019,larsen_deterministic_2019}.

\end{architecturebox}

\subsection{Scalable Gaussian Cluster-State Computation}

Gaussian cluster states can scale to very large numbers of modes with only a few physical sources. Squeezed states generated by optical parametric oscillators are repeatedly interfered using beam splitters and optical delay lines~\cite{van_loock_building_2007,su_experimental_2007,yukawa_experimental_2008}. Time-domain multiplexing has produced one-dimensional CV cluster states containing more than 10,000 modes~\cite{yokoyama_ultra-large-scale_2013}, and later more than one million~\cite{yoshikawa_generation_2016}. In 2019, Asavanant \textit{et al.}~\cite{asavanant_generation_2019} extended this approach to two dimensions, generating a $5\times1240$-site cluster state using only four squeezed-light sources, five beam splitters, and two optical delay lines. A closely related two-dimensional architecture was independently demonstrated by Larsen \textit{et al.}~\cite{larsen_deterministic_2019}. More generally, temporal, spatial, and frequency degrees of freedom provide complementary dimensions for multiplexing~\cite{pfister_continuous-variable_2020,roslund_wavelength-multiplexed_2014,chen_experimental_2014,menicucci_one-way_2008,pysher_parallel_2011,armstrong_programmable_2012,gerke_full_2015,wang_weaving_2014}.

\begin{figure*}[!p]
\centering
\makebox[\textwidth][l]{\normalfont\fontsize{10}{12}\selectfont\itshape Cluster state generation with bulk optics}\\[3pt]
\panel{a}{\textwidth}{\includegraphics[width=0.80\linewidth]{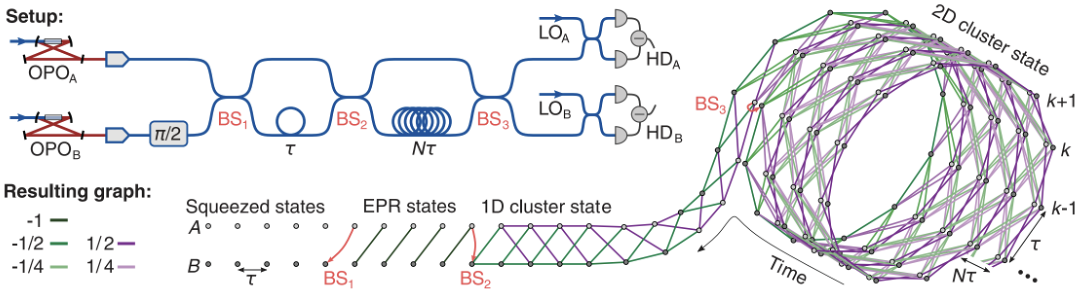}}\\[8pt]
\panel{b}{\textwidth}{\includegraphics[width=0.80\linewidth]{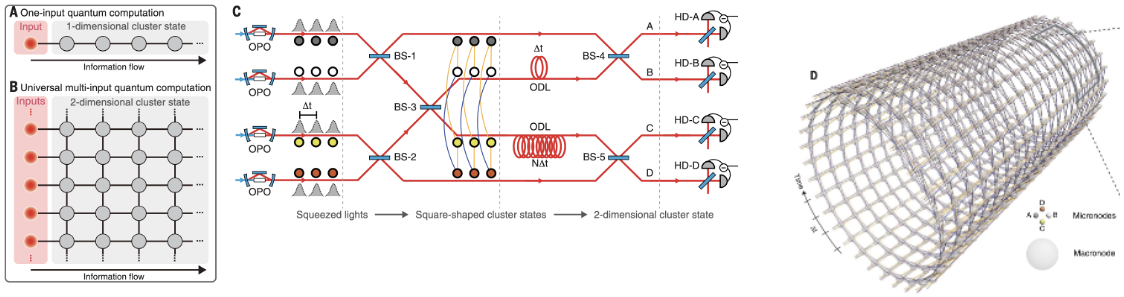}}\\[7pt]
\makebox[\textwidth][l]{\normalfont\fontsize{10}{12}\selectfont\itshape Cluster state generation with integrated optics}\\[3pt]
\panel{c}{\textwidth}{\includegraphics[width=0.85\linewidth]{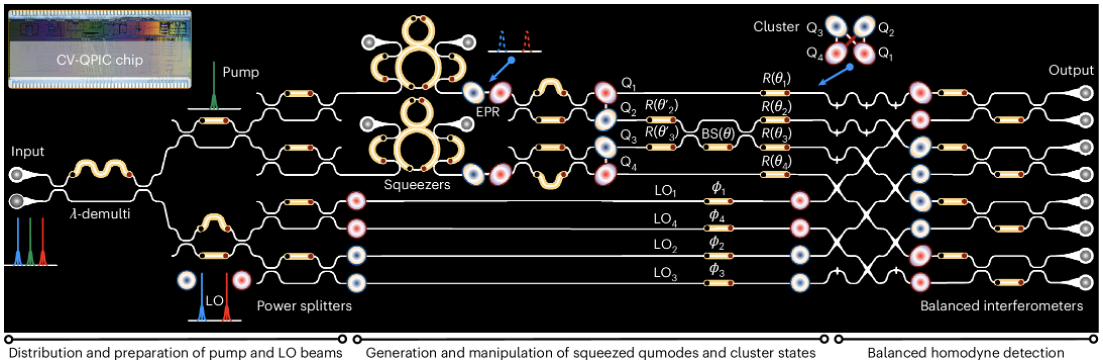}}\\[8pt]
\panel{d}{0.585\textwidth}{\includegraphics[width=0.82\linewidth]{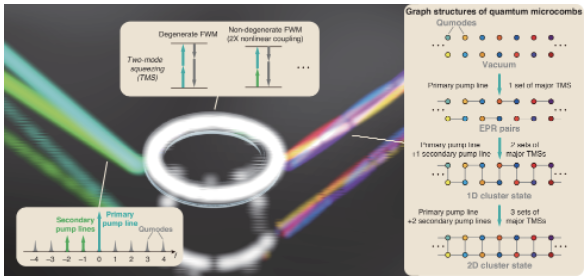}}\hfill
\panel{e}{0.405\textwidth}{\includegraphics[width=0.796\linewidth]{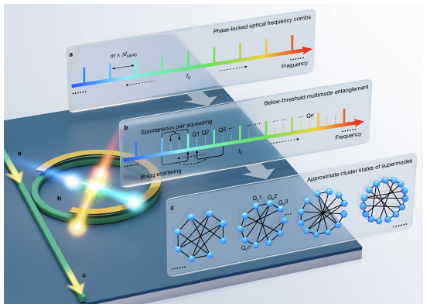}}
\caption{\textbf{Scalable generation of continuous-variable cluster states.}
(a,b) Bulk time-domain-multiplexed two-dimensional cluster-state generators based on squeezed light, beam splitters, and optical delays, demonstrated by Asavanant \textit{et al.}~\cite{asavanant_generation_2019} and Larsen \textit{et al.}~\cite{larsen_deterministic_2019}, respectively. (c--e) Integrated implementations: monolithic generation, manipulation, and homodyne measurement of CV cluster states~\cite{jia_monolithic_2026}; programmable cluster quantum microcombs~\cite{wang_large-scale_2025}; and multipartite cluster-type entanglement in an integrated microcomb~\cite{jia_continuous-variable_2025}. Panels are adapted from the cited references.}
\label{fig:cv-cluster-generation}
\end{figure*}

Integrated photonics is beginning to reproduce these capabilities on chip, with nonlinear waveguides and microresonators providing squeezed light and frequency-domain circuits enabling many optical modes to be generated and manipulated within a compact device. Although integrated implementations have not yet reached the scale of bulk time-multiplexed experiments, they provide a path toward combining squeezing, multiplexing, interferometric processing, and homodyne detection within a scalable platform, as illustrated in Fig.~\ref{fig:cv-cluster-generation}~\cite{yang_squeezed_2021,jia_continuous-variable_2025,jia_monolithic_2026,wang_large-scale_2025}. 

Large Gaussian cluster states alone do not provide universal fault-tolerant quantum computation, for two reasons. First, Gaussian states processed exclusively through Gaussian operations and homodyne measurements can be efficiently simulated classically, so universality requires the introduction of a non-Gaussian resource~\cite{menicucci_universal_2006,bartlett_efficient_2002,ohliger_limitations_2010}. Second, ideal CV cluster states assume infinite squeezing, whereas physical sources provide finite squeezing. Optical loss degrades it further, because it progressively mixes vacuum noise into the squeezed states. The resulting quadrature uncertainty appears as continuous displacement noise and propagates as quantum information is teleported through the cluster~\cite{menicucci_graphical_2011,menicucci_fault-tolerant_2014}. Fault-tolerant CV computation therefore needs both a source of non-Gaussianity and protection against finite-squeezing noise~\cite{menicucci_fault-tolerant_2014,pfister_continuous-variable_2020}.

\subsection{Bosonic Encoding and GKP Fault Tolerance}

The Gottesman--Kitaev--Preskill (GKP) encoding is the most widely studied way to address these requirements. It embeds a discrete logical qubit within a bosonic mode using a non-Gaussian grid state~\cite{gottesman_encoding_2001,terhal_towards_2020,grimsmo_quantum_2021}.

\begin{figure}[!t]
\centering
\panel{a}{\columnwidth}{\includegraphics[width=\linewidth]{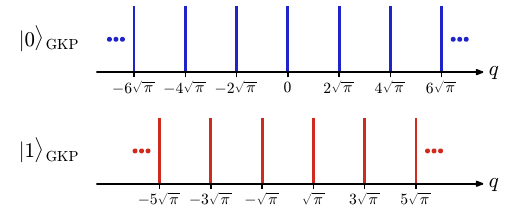}}\\[8pt]
\panel{b}{\columnwidth}{\includegraphics[width=\linewidth]{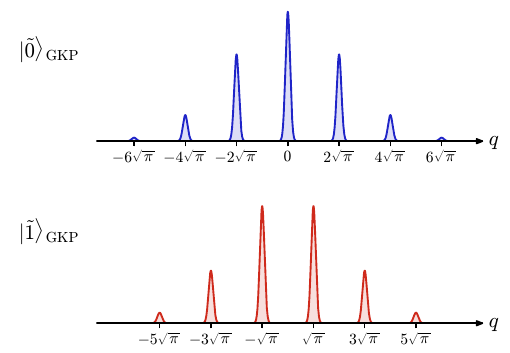}}
\caption{\textbf{GKP logical qubit.}
(a) Ideal square-lattice GKP logical basis states in the infinite-squeezing limit.
(b) Approximate finite-energy GKP states with finite-width peaks and a finite envelope~\cite{gottesman_encoding_2001}.}
\label{fig:gkp}
\end{figure}

For the square GKP code, the logical basis states form periodic combs in the position and momentum quadratures. The two logical states correspond to interleaved lattices separated by $\sqrt{\pi}$, as illustrated in Fig.~\ref{fig:gkp}. Ideal GKP states contain infinitely narrow peaks and therefore require infinite energy. Physical GKP states instead have peaks of finite width under a finite envelope~\cite{gottesman_encoding_2001,glancy_error_2006,grimsmo_quantum_2021}. Their periodic structure is what allows the displacement noise of CV systems to be corrected.

Small shifts in the $q$ and $p$ quadratures can be detected by measuring their displacement relative to the GKP lattice and applying a corrective displacement~\cite{gottesman_encoding_2001,glancy_error_2006,fukui_high-threshold_2018,campagne-ibarcq_quantum_2020,fluhmann_encoding_2019,de_neeve_error_2022}. This matters in measurement-based CV computation, where finite squeezing introduces continuous displacement noise as quantum information is teleported through the cluster~\cite{menicucci_graphical_2011,menicucci_fault-tolerant_2014}. GKP error correction suppresses these small shifts, but sufficiently large displacements can still move the state across a logical decision boundary and appear as discrete Pauli errors on the encoded qubit.

Fault tolerance is therefore obtained by concatenating the GKP code with an outer qubit error-correcting code~\cite{gottesman_encoding_2001,menicucci_fault-tolerant_2014,fukui_high-threshold_2018,noh_fault-tolerant_2020}. The GKP code acts as an inner bosonic code. It corrects continuous displacement errors at the level of each optical mode and converts the remaining failures into discrete qubit-level errors. An outer code, typically a topological code such as the surface code, then corrects these residual errors across many GKP-encoded modes.

The required squeezing has decreased substantially as decoding and outer-code strategies have improved~\cite{fukui_analog_2017,fukui_high-threshold_2018,noh_fault-tolerant_2020,noh_low-overhead_2022}. In the original fault-tolerant CV cluster-state analysis, reducing the GKP-level error probability below a conservative outer-code threshold of $10^{-6}$ required approximately $20.5~\mathrm{dB}$ of squeezing~\cite{menicucci_fault-tolerant_2014}. Fukui \textit{et al.}~\cite{fukui_high-threshold_2018} showed that using the measured value of each displacement in the topological decoder can reduce the requirement below $10~\mathrm{dB}$. Later surface--GKP analyses obtained thresholds near $9.9~\mathrm{dB}$ when finite GKP squeezing is treated as the dominant noise source~\cite{noh_low-overhead_2022}. More complete measurement-based models generally give somewhat higher values; Larsen \textit{et al.}~\cite{larsen_fault-tolerant_2021}, for example, obtained a threshold of approximately $12.7~\mathrm{dB}$ when finite squeezing also enters through cluster-state generation and gate teleportation. These values assume different noise models, cluster architectures, outer codes, and decoders, but modern analyses broadly place the required squeezing in the $10$--$13~\mathrm{dB}$ range.

Source squeezing at these levels has been reached experimentally. Bulk optical systems have demonstrated approximately $15~\mathrm{dB}$ of squeezing~\cite{vahlbruch_detection_2016}, while integrated platforms have reported inferred on-chip squeezing above $10~\mathrm{dB}$~\cite{shen_strong_2025}. More recently, thin-film lithium-niobate waveguides have reached inferred on-chip squeezing approaching $18~\mathrm{dB}$~\cite{karnik_18-db_2026}. The harder problem is now to preserve this squeezing throughout the processor. Propagation loss, coupling loss, switching, imperfect Gaussian operations, and detector inefficiency all degrade the squeezing~\cite{menicucci_fault-tolerant_2014,noh_fault-tolerant_2020,larsen_fault-tolerant_2021}.

\subsection{Generation of Non-Gaussian Resource States}

The non-Gaussian resources required for GKP encoding remain difficult to prepare. Optical GKP states have been generated only recently, by two main approaches: breeding from non-Gaussian precursor states and conditional state synthesis using Gaussian boson sampling circuits~\cite{vasconcelos_all-optical_2010,weigand_generating_2018,takase_gkp_synthesizer_2023,konno_logical_2024,larsen_integrated_2025}.

\subsubsection{Breeding from Non-Gaussian Precursor States}

Breeding constructs the grid structure of a GKP state progressively from simpler non-Gaussian states. The elementary operation consists of interfering two optical Schrödinger-cat states, which are quantum superpositions of coherent states with opposite optical field amplitudes, on a balanced beam splitter and measuring one of the output modes by homodyne detection. Conditioning on an appropriate quadrature outcome projects the remaining mode onto a state with a more complex phase-space structure. By repeating this operation through successive breeding stages, the number of peaks increases progressively, approaching the periodic grid structure characteristic of a GKP state~\cite{vasconcelos_all-optical_2010,weigand_generating_2018,takase_gkp_synthesizer_2023,konno_logical_2024}. Later protocols showed that the dependence on strict post-selection can be reduced or removed by using the homodyne outcomes in classical post-processing or feedforward~\cite{weigand_generating_2018}.

The initial cat states must themselves be prepared with sufficiently large amplitudes and at sufficiently high rates. A conventional approach is photon subtraction from squeezed vacuum~\cite{ourjoumtsev_generating_2006,takahashi_generation_2008,neergaard-nielsen_generation_2006}. A small fraction of the squeezed field is tapped using a beam splitter and measured with a photon detector. Detection of one or more photons heralds the preparation of a photon-subtracted state in the transmitted mode. Appropriate photon subtraction can produce states closely approximating Schr\"odinger-cat states, while subtracting multiple photons enables larger-amplitude non-Gaussian states better suited to subsequent breeding~\cite{ourjoumtsev_generating_2006,takahashi_generation_2008,sychev_enlargement_2017,neergaard-nielsen_generation_2006,ourjoumtsev_generation_2007}. However, photon subtraction is inherently probabilistic, limiting the rate at which these states can be prepared. Takase \textit{et al.}~\cite{takase_generation_2021} proposed a generalized photon-subtraction scheme that is predicted to improve both the cat-state amplitude and the generation rate. Experimentally, Endo \textit{et al.}~\cite{endo_high-rate_2025} demonstrated the subtraction of up to four photons from picosecond squeezed-vacuum pulses, with Wigner-function negativity visible without loss correction.

\begin{figure*}[!t]
\centering
\panel[Breeding protocol]{a}{\textwidth}{\includegraphics[width=1.0\linewidth]{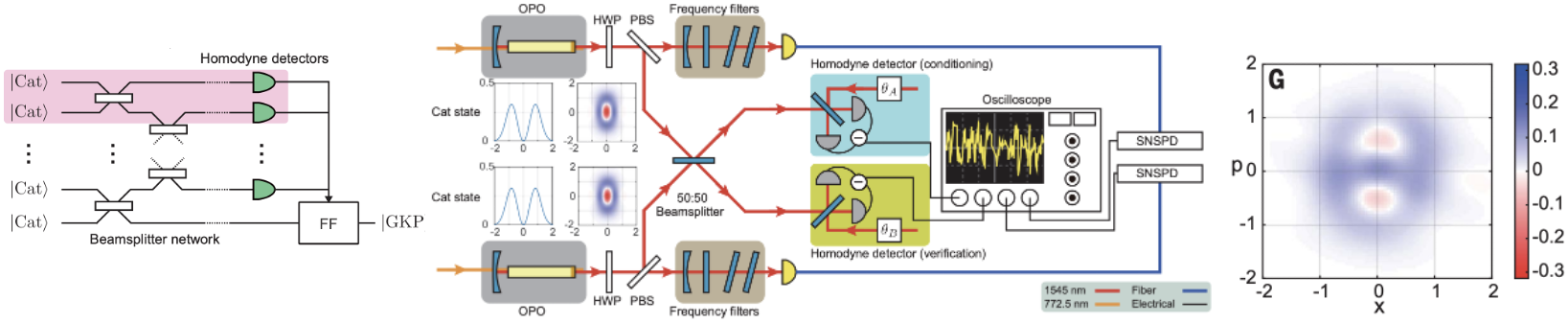}}\\[2pt]
\panel[Gaussian boson sampling synthesizer]{b}{\textwidth}{\includegraphics[width=1.0\linewidth]{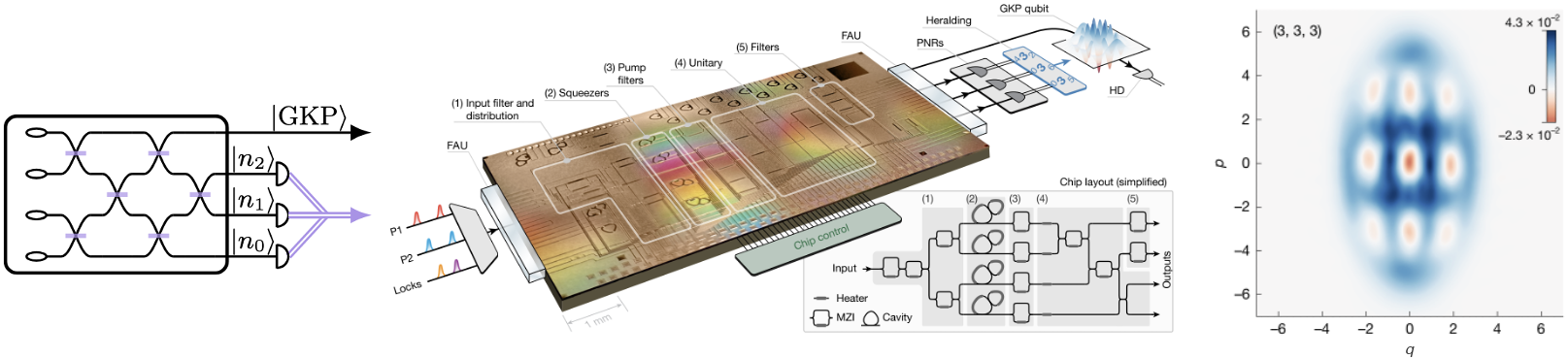}}
\caption{\textbf{Optical generation of non-Gaussian GKP resource states.}
(a) Breeding-based generation: non-Gaussian precursor states are interfered and conditionally measured to build the GKP grid. The figure combines the breeding protocol with the first propagating optical GKP demonstration based on photon-subtracted cat states~\cite{konno_logical_2024}; inline squeezing of injected single-photon states is a more recent way to prepare the precursor cat states~\cite{yu_extensible_2026}.
(b) GBS-based quantum synthesis: squeezed-vacuum states are processed by a linear-optical interferometer, and a photon-number-resolving outcome of $(3,3,3)$ heralds the experimentally reconstructed GKP state in the remaining mode~\cite{larsen_integrated_2025}. Panels (a) and (b) are adapted from Refs.~\cite{konno_logical_2024,larsen_integrated_2025}, respectively.}
\label{fig:gkp-generation}
\end{figure*}

The first experimental generation of a propagating optical GKP state was demonstrated by Konno \textit{et al.}~\cite{konno_logical_2024} using this photon-subtraction-and-breeding strategy, as shown in Fig.~\ref{fig:gkp-generation}(a). The experiment implemented a single breeding stage with homodyne post-selection, producing the characteristic three-peak structure of an approximate GKP state. The reconstructed state corresponded to an effective GKP squeezing of approximately $2.5~\mathrm{dB}$, with a generation rate of approximately $10~\mathrm{Hz}$. The relatively low rate originated primarily from the heralded preparation of the precursor cat states, while the state quality was limited by optical loss, the small amplitude of the initial cats, and the use of only a single breeding stage~\cite{konno_logical_2024}.

More recently, Yu \textit{et al.}~\cite{yu_extensible_2026} demonstrated a different scheme in which the initial non-Gaussian resource is supplied by single-photon states rather than generated through photon subtraction. Each single photon is passed through an inline squeezer, which transforms it directly into a small cat-like state without conditional preparation. Two rounds of breeding then enlarge the cat states, which are interfered and measured by homodyne detection to form the GKP state, with real-time feedforward correcting for the measurement outcomes. The protocol is therefore deterministic in principle once the required single-photon states are available. In the present experiment, however, finite squeezing and optical loss required high-noise homodyne outcomes to be discarded, leaving a residual probabilistic overhead. At an experimental repetition rate of $250~\mathrm{kHz}$, approximately $2\times10^{3}$ GKP states were accepted per second~\cite{yu_extensible_2026}. This is far above the rate of earlier fully post-selected breeding experiments, and better squeezing and lower optical loss could bring the protocol close to deterministic operation.

\subsubsection{GBS-Based Quantum Synthesis}

The GKP state can also be synthesized conditionally using a Gaussian boson sampling (GBS) circuit. Squeezed-vacuum states are processed through a linear-optical interferometer, and photon-number-resolving (PNR) measurements are performed on a subset of the output modes. Conditioning on a specific photon-number pattern projects the unmeasured mode onto a non-Gaussian state approximating the desired GKP resource~\cite{su_conversion_2019,eaton_non-gaussian_2019,fukui_backcasting_2022,takase_gkp_synthesizer_2023}. The same general principle is used in DV photonics to herald nonclassical seed states, such as GHZ resource states, from linear-optical circuits and conditional photodetection.

Larsen \textit{et al.}~\cite{larsen_integrated_2025} demonstrated this approach on an integrated silicon-nitride platform using four squeezed inputs and a programmable interferometer, as illustrated in Fig.~\ref{fig:gkp-generation}(b). The target $(3,3,3)$ detection pattern generated a GKP state with at least four resolvable peaks in both the $q$ and $p$ quadratures and a clear $3\times3$ lattice of negative regions in its Wigner function. This richer phase-space structure is needed to approach fault-tolerant GKP states, but optical loss limited the symmetric effective squeezing of the demonstrated state to approximately $0.62~\mathrm{dB}$. The $(3,3,3)$ outcome occurred with probability $2.9\times10^{-4}$ per attempt. At the repetition rate of $200~\mathrm{kHz}$, this corresponds to approximately 58 states per second, of which approximately 30 were kept after filtering~\cite{larsen_integrated_2025}.

From a hardware perspective, this strategy is attractive because almost the entire state-generation circuit remains Gaussian. Squeezed-light sources and linear interferometry can be implemented directly on chip, while the required non-Gaussianity is introduced only through the final PNR measurement~\cite{su_conversion_2019,fukui_backcasting_2022,takase_gkp_synthesizer_2023,larsen_integrated_2025}. The main limitation is the low probability of obtaining the desired detection pattern. GBS-based GKP generation closely resembles the offline resource-state factories encountered in DV photonic architectures. A difficult quantum resource is prepared probabilistically using simpler optical components and conditional detection, and successful states must subsequently be supplied to the processor through parallelization, multiplexing, switching, and buffering. The bottleneck is the probability of the heralding measurement rather than the preparation of precursor states~\cite{larsen_integrated_2025}.

\subsubsection{Toward Deterministic Non-Gaussian Resource Generation}

As in DV photonics, quantum emitters can supply non-Gaussian input states or directly generate non-Gaussian optical states through coherent light–matter interactions~\cite{hacker_deterministic_2019,hastrup_protocol_2022,yu_extensible_2026}.

In the first case, a deterministic single-photon source provides the non-Gaussian resource, while an inline squeezing operation transforms the single-photon state into a small cat-like state. The squeezing operation itself is deterministic and Gaussian. The non-Gaussianity originates from the injected single photon, while squeezing reshapes its phase-space distribution into the cat-like precursor required for breeding~\cite{yu_extensible_2026}. A deterministic supply of single photons could remove the probabilistic cat-state-preparation step altogether, leaving finite squeezing, optical loss, synchronization, and feedforward-based breeding as the main practical limitations~\cite{somaschi_nearoptimal_2016,ding_ondemand_2016,tomm_bright_2021,yu_extensible_2026}.

In the second case, the non-Gaussian optical state is generated directly through a coherent matter--light interaction. Hacker \textit{et al.}~\cite{hacker_deterministic_2019} demonstrated the relevant physical primitive by reflecting a coherent optical pulse from a cavity containing a single atom prepared in a spin superposition. Because the phase acquired by the reflected field depends on the atomic state, the interaction transfers the spin superposition to the optical field and, after spin measurement, produces a propagating Schr\"odinger-cat state. Building on this interaction, Hastrup and Andersen~\cite{hastrup_protocol_2022} proposed a cavity-QED protocol in which repeated spin-dependent reflections and phase-space displacements progressively construct an optical GKP state. By combining cavity-generated cat states with breeding, they predict GKP states exceeding $10~\mathrm{dB}$ of effective squeezing, with deterministic operation possible in principle through appropriate feedforward.

\subsection{Hybrid Gaussian--GKP Fault-Tolerant Architectures}

\subsubsection{Swap-Outs in Hybrid Gaussian--GKP Clusters}

Squeezed states are available at large scale, whereas high-quality optical GKP states remain scarce. Bourassa \textit{et al.}~\cite{bourassa_blueprint_2021} proposed a hybrid architecture that relaxes this requirement by allowing GKP states and ordinary squeezed-vacuum states to coexist within the same fault-tolerant cluster~\cite{pantaleoni_hidden_2021}. Both types of states can be entangled using the same Gaussian CV $CZ$ operation, so the cluster-generation circuit does not need to change depending on which resource is available~\cite{baragiola_all-gaussian_2019,pantaleoni_subsystem_2021,pantaleoni_hidden_2021}.

\begin{figure}[!t]
\centering
\panel{a}{\columnwidth}{\includegraphics[width=0.78\linewidth]{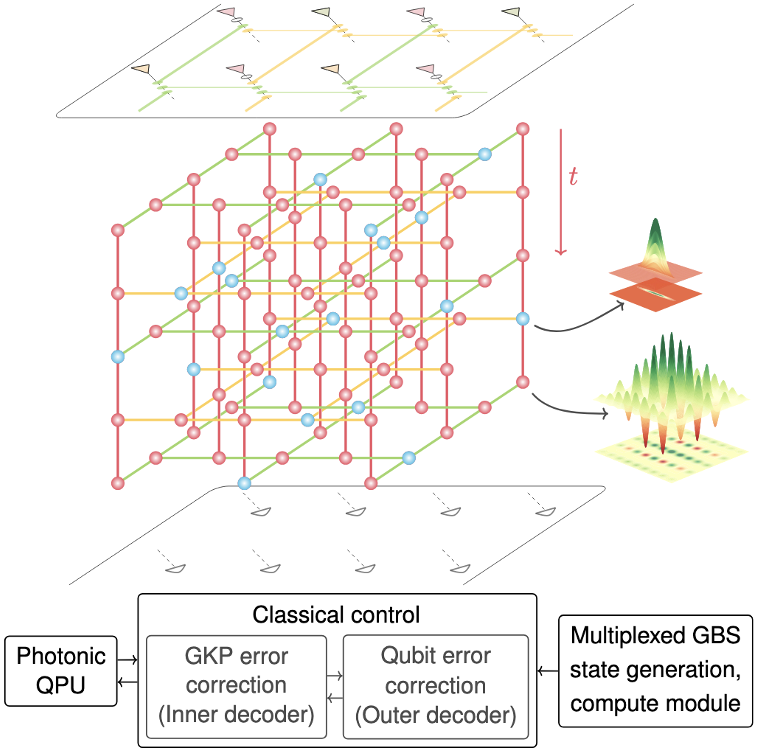}}\\[14pt]
\panel{b}{\columnwidth}{\includegraphics[width=0.95\linewidth]{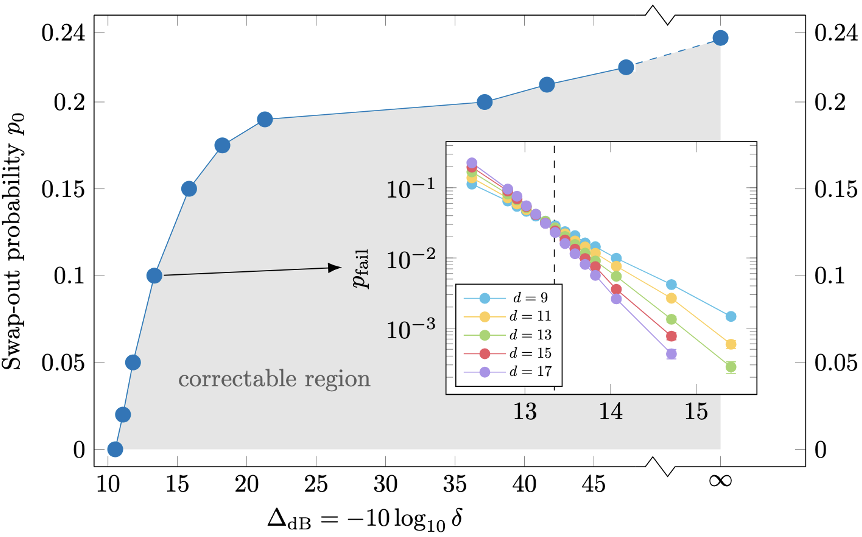}}
\caption{\textbf{Hybrid Gaussian--GKP architecture and fault-tolerance threshold.} (a) Hybrid RHG resource state containing both GKP modes (red) and squeezed-vacuum modes (blue). When probabilistic GKP generation fails, a deterministically available squeezed state is inserted at the corresponding location as a swap-out. The continuous homodyne outcomes and the known swap-out locations are incorporated into the decoding. (b) Simulated fault-tolerance boundary as a function of the swap-out probability $p_0$ and the squeezing level. Increasing the available squeezing allows a larger fraction of GKP states to be replaced by squeezed-vacuum modes while remaining within the correctable region. Panels (a) and (b) are adapted from Ref.~\cite{bourassa_blueprint_2021}.}
\label{fig:hybrid_gkp}
\end{figure}

This compatibility allows probabilistic GKP generation to be incorporated directly into the cluster construction. Multiple state generators can be multiplexed to supply a GKP state at each location. If all attempts fail, a deterministically available momentum-squeezed state is inserted instead, a substitution termed a \textit{swap-out}~\cite{bourassa_blueprint_2021}. The resulting RHG cluster contains both GKP-encoded and Gaussian modes, as illustrated in Fig.~\ref{fig:hybrid_gkp}. Because the location of each swap-out is known, this information can be incorporated into the decoding rather than treating the substitution as an unknown error. The Gaussian mode also remains part of the entangled cluster, allowing useful information to be retained despite the absence of the intended GKP state~\cite{bourassa_blueprint_2021,pantaleoni_modular_2020,pantaleoni_subsystem_2021,pantaleoni_hidden_2021}.

The threshold depends on both the quality of the GKP states and the fraction of cluster locations that are swapped out. Assuming that input-state noise dominates over optical loss and imperfections in the physical $CZ$ operations, the architecture has a squeezing threshold of approximately $10.5~\mathrm{dB}$ when $p_0=0$. At $15~\mathrm{dB}$ of squeezing, swap-out probabilities up to $p_0=0.133$ can be tolerated, while in the high-squeezing limit the threshold approaches $p_0\simeq0.236$~\cite{bourassa_blueprint_2021}. Quality can thus be traded for availability. Better squeezing permits a larger fraction of the difficult non-Gaussian resources to be replaced by deterministic Gaussian states.

Later proposals relaxed these requirements. Tzitrin \textit{et al.}~\cite{tzitrin_fault-tolerant_2021} removed the inline squeezing and the reconfigurable optics, leaving a static circuit of beam splitters, phase shifters, and delay lines. This architecture has a squeezing threshold of $10.1~\mathrm{dB}$ when all modes are GKP states, and in the limit of infinite squeezing and no loss it tolerates swap-out probabilities up to approximately $0.71$, about three times the original value. The tolerance is this high because each lattice site is built from four modes, and the site acts as a squeezed state only if all four are swapped out. Walshe \textit{et al.}~\cite{walshe_linear-optical_2025} extended the linear-optical approach to arbitrary error-correcting codes, including qLDPC codes. In their simulations, the qLDPC codes have thresholds between approximately $10.6$ and $10.9~\mathrm{dB}$, close to that of the surface code, with substantially higher encoding rates.

\subsubsection{System-Level Implementation}

With swap-outs, the non-Gaussian state factories do not need to supply a successful GKP state at every clock cycle. This reduces the required degree of multiplexing, switching, and buffering associated with probabilistic state preparation~\cite{bourassa_blueprint_2021,aghaee_scaling_2025}. It also allows the hardware for non-Gaussian state generation to remain physically separated from the predominantly Gaussian processing network. In particular, cryogenic PNR detection can be confined largely to the GKP-state factories, while cluster generation, routing, homodyne detection, and feedforward can in principle operate using room-temperature photonic hardware~\cite{bourassa_blueprint_2021,aghaee_scaling_2025}.

The remaining challenge is optical loss. Loss broadens the effective GKP noise and simultaneously degrades the squeezed-vacuum states used as substitutes. The original threshold analysis assumes that input-state noise dominates and does not include a complete treatment of propagation loss or imperfect $CZ$ operations~\cite{bourassa_blueprint_2021}. Tzitrin \textit{et al.}~\cite{tzitrin_fault-tolerant_2021} later included uniform photon loss in the noise model together with finite squeezing.

Aghaee Rad \textit{et al.}~\cite{aghaee_scaling_2025} built a small-scale version of a GKP-based processor, named Aurora, from 35 photonic chips. It combines heralded non-Gaussian state preparation, real-time multiplexing, a cluster state entangled across separate chips, and a distance-2 repetition code with real-time decoding. The functions of the architecture are thus present, but not yet the performance. The authors estimate that fault tolerance requires loss budgets of about $1\%$, whereas Aurora loses about $56\%$ in the heralding paths and more than $95\%$ in the heralded optical paths.

\subsection{Architectural Summary}
CV photonic architectures encode quantum information in the field quadratures of optical modes. Squeezed light and linear optics generate the cluster state, and homodyne measurements drive the computation. The difficulty lies in fault tolerance, which combines GKP error correction with an outer code, such as the RHG code, and requires both high-quality GKP states and very low optical loss. The optical GKP states demonstrated so far remain well below the required effective squeezing.

\section{Discussion and Outlook}

\subsection*{Comparing Photonic Architectures}

Photonic quantum computing encompasses several distinct architectures, largely because strong deterministic photon--photon interactions are difficult to realize, but also because photons can encode quantum information in several ways~\cite{kok_linear_2007,obrien_photonic_2009,flamini_photonic_2019,wang_integrated_2020,takeda_toward_2019}. These approaches differ in how entanglement is generated, quantum information is encoded and processed, and the resources required for fault tolerance are supplied~\cite{bartolucci_fusion-based_2023,wein_minimizing_2024,gliniasty_spin-optical_2024,bourassa_blueprint_2021}.

Loss thresholds, squeezing requirements, source efficiencies, gate fidelities, matter coherence times, and resource counts describe different physical limitations and are generally evaluated under different error models and hardware assumptions~\cite{bartolucci_comparison_2025,wein_minimizing_2024,chan_tailoring_2025,ostmann_nonlinear_2026,arwas_blueprint_2026,gliniasty_spin-optical_2024,bourassa_blueprint_2021}. Improvements in one metric can also introduce additional hardware requirements. For example, increasing photon-loss tolerance through local encoding (Sec.~II.B) requires larger resource states, while near-deterministic entangling operations can reduce this overhead at the cost of more demanding physical interactions~\cite{bartolucci_comparison_2025,wein_minimizing_2024,chan_tailoring_2025}.

All these architectures require very low optical loss, although their thresholds rest on different assumptions. The fusion-based schemes discussed above tolerate a total loss of roughly $7$ to $12\%$ per photon~\cite{bartolucci_comparison_2025,chan_tailoring_2025,ostmann_nonlinear_2026}. Spin--optical architectures tolerate roughly $3$ to $6\%$~\cite{gliniasty_spin-optical_2024,dessertaine_enhanced_2024}, and the GKP-based architecture behind Aurora only about $1\%$~\cite{aghaee_scaling_2025}.

The physical requirements also differ substantially between approaches. All-photonic DV architectures rely on resource-state generation, multiplexing, and loss-tolerant fusion networks to overcome probabilistic entangling operations~\cite{bartolucci_fusion-based_2023,bombin_increasing_2023,wein_minimizing_2024}. Matter-assisted architectures can reduce some of this photonic overhead but introduce requirements on emitter uniformity, spin coherence, and light--matter interaction fidelity~\cite{wein_minimizing_2024,chan_tailoring_2025,ostmann_nonlinear_2026,arwas_blueprint_2026}. Spin--optical processors use photons primarily to connect stationary qubits, making photon loss, remote-entanglement rates, and memory coherence central constraints~\cite{gliniasty_spin-optical_2024,simmons_scalable_2024}. CV architectures allow deterministic generation of large Gaussian entangled states, but fault tolerance requires high-quality non-Gaussian resources and protection against finite-squeezing noise~\cite{menicucci_fault-tolerant_2014,bourassa_blueprint_2021,konno_logical_2024,larsen_integrated_2025}.

These differences highlight the importance of designing the hardware and quantum error correction (QEC) together. Fusion networks tailored to sequential emitters, non-local codes supported by photonic interconnects, and hybrid Gaussian--GKP cluster states demonstrate how the choice of error-correcting code can be matched to the native operations, connectivity, and dominant error mechanisms of the physical platform~\cite{chan_tailoring_2025,malcolm_computing_2026,bourassa_blueprint_2021,moody_roadmap_2022}.

\subsection*{Convergence of Photonic Architectures}

The architectural approaches discussed in this review are not necessarily mutually exclusive. Matter qubits can be used to prepare photonic resource states, participate in hybrid computational resources, or store quantum information while photons provide connectivity~\cite{wein_minimizing_2024,arwas_blueprint_2026,gliniasty_spin-optical_2024}. Similarly, discrete- and continuous-variable encodings can be combined within the same physical system~\cite{andersen_hybrid_2015,takeda_toward_2019}.

An example is the hybrid qubit proposed by Lee \textit{et al.}~\cite{lee_fault-tolerant_2024}, which combines a bosonic cat code with a single-photon qubit. The two components provide complementary properties. The bosonic cat encoding offers protection against photon loss, reducing the additional multiqubit encoding needed to tolerate this error. The single-photon component makes the logical basis states exactly orthogonal, avoiding the finite overlap between coherent states at finite amplitude. The resulting hybrid encoding also supports efficient linear-optical fusion operations, reducing the resource overhead required for fault-tolerant computation~\cite{lee_fault-tolerant_2024}.

An important difference remains in the development of fault-tolerant DV and CV architectures. DV photonics has produced a broad range of detailed proposals, including fusion-based, emitter-assisted, and spin--optical architectures. Complete fault-tolerant CV architectures have also been proposed, notably by Xanadu~\cite{bourassa_blueprint_2021,tzitrin_fault-tolerant_2021,walshe_linear-optical_2025}, but fewer alternatives have been explored~\cite{takeda_toward_2019,terhal_towards_2020,grimsmo_quantum_2021}. This contrasts with the experimental maturity of Gaussian photonic hardware, where strong squeezing, deterministic Gaussian operations, homodyne detection, and large-scale multimode cluster-state generation have already been demonstrated~\cite{yokoyama_ultra-large-scale_2013,vahlbruch_detection_2016,asavanant_generation_2019,larsen_deterministic_2019,jia_monolithic_2026}. A general threshold theorem for GKP-based CV quantum computation was established only recently~\cite{matsuura_continuous-variable_2026}.

The gap between large-scale Gaussian cluster-state demonstrations and fault-tolerant CV computation lies mainly in preparing non-Gaussian resources with the quality and at the rate that these architectures require. Optical GKP-state generation has only recently been demonstrated experimentally, and supplying these states at the scale of a fault-tolerant processor remains to be demonstrated~\cite{bourassa_blueprint_2021,konno_logical_2024,larsen_integrated_2025,yu_extensible_2026}. The hybrid Gaussian--GKP architecture discussed in Sec.~IV provides one example of how the computational architecture can be adapted to the limited availability of non-Gaussian resources. Further approaches that explicitly account for probabilistic GKP generation, finite squeezing, and optical loss may lead to architectures that differ substantially from direct adaptations of DV fault-tolerance schemes.

\subsection*{Hardware Integration and Manufacturability}

Beyond the underlying computational models, large-scale photonic processors require reproducible fabrication and integration of quantum and classical components~\cite{wang_integrated_2020,adcock_advances_2021,elshaari_hybrid_2020,moody_roadmap_2022,pelucchi_potential_2022}. A fault-tolerant machine, for example one based on fusion networks, may need thousands to millions of sources, switches, interferometers, and detectors~\cite{psiquantum_manufacturable_2025}. Aligning and stabilizing that many elements on an optical table is not realistic, so scaling up will rely on photonic integrated circuits (PICs). Every component a photon crosses adds loss, and it is the sum of these losses that must stay below the threshold of the architecture. Table~\ref{tab:components} lists the loss demonstrated so far for the main components.

\begin{table*}[!t]
\centering
\small
\setlength{\tabcolsep}{4pt}
\renewcommand{\arraystretch}{1.1}
\begin{tabular}{p{0.29\textwidth}p{0.33\textwidth}p{0.14\textwidth}p{0.14\textwidth}}
\toprule
\raggedright\textbf{Component} & \raggedright\textbf{Platform} & \raggedright\textbf{Efficiency} & \raggedright\textbf{Loss} \tabularnewline
\midrule
\multicolumn{4}{l}{\textit{Sources}} \tabularnewline
\raggedright Single photons into fiber & \raggedright Quantum dot in a microcavity~\cite{ding_high-efficiency_2025} & $71.2\%$ & $1.5$ dB \tabularnewline
\raggedright Single photons into on-chip waveguide & \raggedright Quantum dot in a GaAs waveguide~\cite{uppu_scalable_2020} & $84\%$ & $0.76$ dB \tabularnewline
\raggedright Single photons, incl.\ detection & \raggedright Single atom in a cavity~\cite{thomas_efficient_2022} & $43.2\%$ & $3.6$ dB \tabularnewline
\raggedright GKP states, path to detectors & \raggedright Silicon nitride chip~\cite{larsen_integrated_2025} & $78$--$82\%$ & $0.9$--$1.1$ dB \tabularnewline
\midrule
\multicolumn{4}{l}{\textit{Circuits}} \tabularnewline
\raggedright Fiber-to-chip coupler & \raggedright Silicon nitride~\cite{psiquantum_manufacturable_2025} & $98.8\%$ & $0.05$ dB \tabularnewline
\raggedright Waveguide & \raggedright Silicon nitride~\cite{psiquantum_manufacturable_2025} & -- & $0.5$ dB/m \tabularnewline
\raggedright Waveguide & \raggedright Thin-film lithium niobate~\cite{zhang_monolithic_2017} & -- & $2.7$ dB/m \tabularnewline
\raggedright Beam splitter & \raggedright Silicon nitride~\cite{psiquantum_manufacturable_2025} & $99.99\%$ & $0.0005$ dB \tabularnewline
\raggedright Waveguide crossing & \raggedright Silicon nitride~\cite{psiquantum_manufacturable_2025} & $99.97\%$ & $0.001$ dB \tabularnewline
\raggedright Pump filter & \raggedright Silicon~\cite{psiquantum_manufacturable_2025} & $\sim79\%$ & $\sim1$ dB \tabularnewline
\raggedright Fast phase shifter & \raggedright Barium titanate~\cite{alexander_manufacturable_2024} & $\sim98\%$ & $\sim0.1$ dB \tabularnewline
\midrule
\multicolumn{4}{l}{\textit{Detectors}} \tabularnewline
\raggedright Single-photon, fiber-coupled & \raggedright Superconducting nanowire~\cite{reddy_superconducting_2020} & $98.0\%$ & $0.09$ dB \tabularnewline
\raggedright Single-photon, on-chip & \raggedright Superconducting nanowire~\cite{psiquantum_manufacturable_2025} & $93.4\%$ & $0.30$ dB \tabularnewline
\raggedright Photon-number-resolving, on-chip & \raggedright Superconducting nanowire~\cite{psiquantum_manufacturable_2025} & $98.9\%$ & $0.05$ dB \tabularnewline
\raggedright Homodyne & \raggedright Photodiodes~\cite{larsen_integrated_2025} & $97\%$ & $0.13$ dB \tabularnewline
\bottomrule
\end{tabular}
\caption{\textbf{Demonstrated loss of photonic components.}}
\label{tab:components}
\end{table*}

Silicon benefits from mature foundry fabrication, but its demonstrated propagation losses are high compared with the loss budgets given above. The best silicon waveguides lose between about $0.07$ and $0.4$~dB/cm~\cite{horikawa_low-loss_2016,zhang_ultralow-loss_2022}, while a $7.5\%$ threshold allows only $0.34$~dB in total. Silicon is therefore suitable for short circuits but not for the long delays and large switching networks that fault tolerance requires~\cite{alexander_manufacturable_2024}. Silicon nitride has a lower index contrast and much lower loss. A propagation loss of $0.5$~dB/m has been reported in waveguides made in a commercial foundry, along with splitters and crossings that lose about $0.001$~dB or less~\cite{psiquantum_manufacturable_2025}. Silicon nitride, however, has no intrinsic second-order nonlinearity, and the thermal phase shifters commonly used in silicon photonics are too slow for multiplexing and feedforward. Fast modulation is therefore moving toward low-loss second-order materials. Thin-film lithium niobate combines electro-optic modulation~\cite{wang_integrated_2018} with waveguide losses as low as $2.7$~dB/m~\cite{zhang_monolithic_2017}, and barium titanate (BTO) phase shifters with about $0.1$~dB of loss have been reported in a preprint~\cite{alexander_manufacturable_2024}.

Sources and detectors are harder to integrate. Quantum dots and color centers can emit single photons deterministically, but they must be cooled, typically to about 4~K, to emit indistinguishable photons~\cite{holewa_solid-state_2025}. The most efficient single-photon detectors are superconducting nanowires, which also require cryogenic temperatures. When they are integrated on the chip, the whole circuit must be cooled as well~\cite{reddy_superconducting_2020,psiquantum_manufacturable_2025}. The photons must also be coupled efficiently into the PIC. A quantum dot can feed a waveguide made in its own GaAs chip with $84\%$ efficiency~\cite{uppu_scalable_2020}, but low-loss circuits are made in other materials, and the transfer between the two is still inefficient. For a quantum dot source placed on a silicon nitride waveguide, a recent study estimates an overall efficiency of $16.5\%$, compared with $91.8\%$ in the design~\cite{fujita_quantum_2026}. The alternative is to collect the photons in a fiber first. The best such source loses $1.5$~dB before the photons reach the chip~\cite{ding_high-efficiency_2025}, more than a fiber-to-chip coupler, a BTO phase shifter, and an on-chip detector combined (Table~\ref{tab:components}). This source exceeds the $2/3$ efficiency threshold derived for a different linear-optical scheme based on cluster states~\cite{ding_high-efficiency_2025,varnava_how_2008}, but its loss is still several times the total that the fusion networks above tolerate, so missing photons must be heralded and replaced through multiplexing, or the sources improved.

Integration is thus necessary for scaling, but in terms of loss it still lags behind bulk optics. Squeezing shows this clearly, because any loss degrades it. Bulk sources have reached $15$~dB of directly measured squeezing~\cite{vahlbruch_detection_2016}, whereas a silicon nitride microring has given $3.7$~dB~\cite{shen_strong_2025}. The squeezing generated inside the chip is higher, with inferred values of $10.7$~dB for the same microring~\cite{shen_strong_2025} and $18$~dB for a lithium niobate waveguide reported in a preprint~\cite{karnik_18-db_2026}. Much of it is lost between the chip and the detector. Fiber--chip coupling, cryogenic interfaces, control electronics, and fabrication yield become increasingly important as the number of devices grows~\cite{adcock_advances_2021,moody_roadmap_2022,pelucchi_potential_2022}. Demonstrating high performance in an individual device is therefore insufficient. The required specifications must be maintained across the complete photonic circuit and its associated control and detection systems~\cite{psiquantum_manufacturable_2025,aghaee_scaling_2025}.

The next challenge is to demonstrate that these physical components can operate together at the rates and fidelities required for fault tolerance. Photon generation, entangling operations, optical routing, detection, and feedforward must satisfy the error and resource budgets of the chosen quantum error-correcting code simultaneously~\cite{rudolph_optimistic_2017,bartolucci_fusion-based_2023,bourassa_blueprint_2021,psiquantum_manufacturable_2025,aghaee_scaling_2025}.

To date, no fault-tolerant photonic quantum computer has been demonstrated. Experiments remain noisy and of intermediate scale, such as Gaussian boson sampling~\cite{zhong_advantage_2020,madsen_quantum_2022,liu_gaussian_2026} and the modular processor Aurora~\cite{aghaee_scaling_2025}. These machines typically use on the order of a hundred sources and detectors, far from the thousands to millions of components that fault tolerance may require. The components themselves, however, can now be made in commercial foundries~\cite{psiquantum_manufacturable_2025}. The passive circuits and detectors demonstrated there are approaching the performance required for fault tolerance. Photon sources and GKP states still need large improvements. The optical GKP states discussed in Sec.~IV reach $0.62$~dB~\cite{larsen_integrated_2025} and $2.5$~dB~\cite{konno_logical_2024} of effective squeezing, compared with the $10$--$13$~dB required. Demonstrating a universal fault-tolerant photonic quantum computer is therefore partly a system and engineering problem, but progress in device physics remains essential. Depending on the architecture, separate emitters must produce indistinguishable photons, spins must stay coherent over many emission cycles, interactions between single photons must become strong without adding loss, or non-Gaussian states must reach much higher squeezing. Larger-scale manufacturing alone will not remove these limits. Progress on both fronts will require close collaboration between physicists, materials scientists, photonic and electronic circuit designers, computer scientists, and computer architects.

\section*{Acknowledgments}

We thank Paul Alsing for reviewing the manuscript and for helpful feedback. This work was supported by the Empire Innovation Program (EIP) under Proposal No.~190014, University at Albany startup funds, and the National Science Foundation (NSF) CAREER Award No.~ECCS-2543653. The authors acknowledge support from the New York State Center of Excellence in Nanoelectronics and Nanotechnology (CENN) at the University at Albany through its Graduate Fellowship Program. The authors used Claude (Anthropic) to assist in preparing the text and figures of this manuscript, and take full responsibility for its content.

\emergencystretch=3em
\bibliographystyle{apsrev4-2}
\renewcommand{\bibsection}{\section*{References}}
\bibliography{refs}

\end{document}